\documentclass[aps,prd,reprint,nofootinbib,superscriptaddress,floatfix]{revtex4-2}
\usepackage[T1]{fontenc}
\usepackage{amsmath,amssymb,bm,graphicx,booktabs,array,tabularx,slashed}
\usepackage{microtype,mathrsfs}
\usepackage[colorlinks=true,linkcolor=blue,citecolor=blue,urlcolor=blue]{hyperref}
\usepackage{placeins}
\newcommand{\BR}{\mathcal B}
\newcommand{\gev}{\,\mathrm{GeV}}
\newcommand{\tb}{\tan\beta}

\newcommand{\Ztwo}{\mathbb Z_2}
\newcommand{\MS}{\overline{\mathrm{MS}}}
\newcommand{\Pinv}{P_{\rm inv}}
\newcommand{\Teff}{\theta_{\rm eff}}
\newcommand{\dd}{\mathrm d}
\newcommand{\hcs}{\mathrm{h.c.}}
\hypersetup{pdftitle={Charged-Higgs-dominated scalar production in B+ to K+ plus missing energy},pdfauthor={Fayez Abu-Ajamieh and Iyad Mahmoud},pdfkeywords={Belle II, charged Higgs, scalar portal, Type-Y 2HDM}}
\begin{document}
\title{Charged-Higgs-dominated scalar production in \texorpdfstring{$B^+\to K^++E_{\rm miss}$}{B+ to K+ + missing energy}}
\author{Fayez Abu-Ajamieh}
\email{fayezabuajamieh@gmail.com}
\affiliation{Formerly at the Indian Institute of Science, Bengaluru, India}

\author{Iyad Mahmoud}
\email{iyad_ma@yahoo.com}
\affiliation{Amman, Jordan}

\begin{abstract}
We investigate charged-Higgs-dominated production of a light CP-even singlet in $B^+\to K^++E_{\rm miss}$ in a natural-flavor-conserving Type-Y Two-Higgs-Doublet Model (2HDM). A hierarchical linear portal produces an unsuppressed $SH^+H^-$ coupling and a tree-level SM-Higgs admixture suppressed at large $\tan\beta$. Using established one-loop matching, we construct benchmarks with heavy masses $0.8$--$1\,\mathrm{TeV}$ and signed charged-Higgs amplitude shares of $78$--$86\%$ at $\mu_R=\mu_0=M$. This dominance is conditional on the portal boundary: for benchmark BP2, refitting at $\mu_0=M/2$ to $2M$ changes the share to about $0.70$--$1.12$; wider boundary excursions can induce destructive interference. The benchmarks reproduce the reference invisible rate $9.2\times10^{-6}$ at $m_S=2.10\gev$. We examine heavy thresholds and vacuum structure. The reference pole lies within Belle's charm-background veto, but the nearby reported $90\%$ CL limit at $2.118\gev$ is about seven times below the reference rate, indicating strong tension with the narrow-resonance interpretation of the Belle II data. A matched-production reference estimate leaves benchmark BP2 marginally above the central CMS bottom-associated limit and benchmarks BP1/BP3 below it, motivating targeted heavy-Higgs searches. A Dirac neutrino portal eliminates stable massive dark daughters and gives early depletion in a simplified thermal calculation. Neither global experimental viability nor full nucleosynthesis consistency is established. We identify a conditional production regime and concrete collider targets, independently of whether the Belle II two-body interpretation is confirmed.

\end{abstract}
\maketitle

\section{Introduction}\label{sec:intro}
Rare flavor-changing $B$ decays are among the most sensitive probes of physics Beyond the Standard Model (BSM). In particular, a new light particle can be produced in a $b\to s$ transition and leave the detector without a visible signature. The recent Belle II measurement of $B^+\to K^+\nu\bar\nu$ has renewed interest in this possibility~\cite{BelleII:2023esi,Altmannshofer:2023hkn,McKeen:2023,He:2024,Datta:2023,Bolton:2025a,Bolton:2025b}. An important feature of this measurement is that the missing-energy distribution contains information beyond the total rate. While the SM produces a continuous spectrum from three-body decays, the process $B^+\to K^+X$, where $X$ is a new invisible particle, produces a peak at $q^2=m_X^2$. Using the public Belle II likelihood~\cite{BelleII:2025lik}, G\"artner \emph{et al.} find a preference for a narrow state with mass $m_X=2.1^{+0.2}_{-0.1}\gev$ and $\BR(B^+\to K^+X)P_{\rm inv}=(9.2^{+1.8}_{-3.4})\times10^{-6}$~\cite{Gartner:2026}. Here $P_{\rm inv}$ denotes the probability that the new state and its decay products give an invisible event (before experimental selection). The quoted errors describe $68\%$ highest-density credible intervals. We use the central mass and rate as reference inputs; these asymmetric fit uncertainties are distinct from the form-factor uncertainties below. The dedicated Belle invisible-particle search~\cite{Belle:2026FIP} excludes the two-body interpretation at neighboring tested masses but provides no on-shell bound in its vetoed intervals. As discussed in Sec.~\ref{sec:tests}, the proximity of the reference mass to the upper edge of a charm-background veto suggests substantial tension between the Belle bound and the narrow-resonance interpretation of Belle II. This tension applies to any model predicting the same narrow invisible signal. We retain the Belle II central values to investigate the production mechanism, rather than as evidence of an experimentally allowed point.

One possibility is that $X$ is a CP-even scalar that mixes with the SM Higgs boson. In such scenarios, the mixing angle controls both the $b\to sX$ amplitude and the couplings responsible for visible decays~\cite{Kachanovich:2020,Ovchynnikov:2023}. This connection can make it difficult to obtain a sufficiently large invisible signal while keeping the light scalar weakly coupled to the SM. It is thus interesting to ask whether the production amplitude can arise mainly from an interaction that is not proportional to the singlet--Higgs mixing.

In this work, we investigate this possibility in a natural-flavor-conserving two-Higgs-doublet model (2HDM) supplemented by a real singlet. The extra doublet introduces a charged Higgs boson, and the singlet may couple directly to a pair of charged Higgs states. The flavor-changing scalar penguin then receives a contribution in which the light scalar is emitted from the internal charged-Higgs line. This contribution follows from the general one-loop 2HDM matching of Arnan \emph{et al.}~\cite{Arnan:2017lxi}; and we point that related charged-scalar effects in flavor-changing Higgs vertices were investigated in Ref.~\cite{Arco:2023}. Our purpose is not to introduce a new loop topology, but to examine whether this known contribution can dominate the production of a light, predominantly singlet state with a fully specified scalar potential.

The essential observation is straightforward. When $\tb=v_2/v_1$ is large, the doublet $\Phi_1$ is almost orthogonal to the direction that acquires the electroweak vacuum expectation value (VEV). A linear interaction $s|\Phi_1|^2$ therefore couples the singlet strongly to the heavy doublet, and hence to $H^+H^-$, while its contribution to mixing with the SM-like Higgs is suppressed by $1/\tb^2$. Moreover, the charged-Higgs quark couplings in Types II and Y satisfy $\zeta_u\zeta_d=-1$, so the corresponding penguin term does not disappear at large $\tb$. We focus on Type Y, which avoids the enhanced charged-lepton coupling of Type II. It should be emphasized, however, that the doublet $\mathbb Z_2$ also allows $s|\Phi_2|^2$. Setting the coefficient of this second portal to zero is a boundary condition, not a consequence of the symmetry, and its radiative stability must be investigated.

Several ingredients of this setup have been studied previously. The flavor-changing interactions of CP-even and CP-odd singlets were considered in supersymmetric extensions by Hodgkinson and Pilaftsis~\cite{Hodgkinson:2008}. CP-even singlet mediators in 2HDMs were examined by Bell, Busoni, and Sanderson~\cite{Bell:2017portal}, and the general N2HDM contains independent couplings of the singlet to both doublets~\cite{Muhlleitner:2016}. Delaunay \emph{et al.} also study light singlets with interactions beyond Higgs mixing, including a 2HDM-plus-singlet realization, concentrating on sub-GeV meson decays rather than the Type-Y charged-Higgs regime considered here~\cite{Delaunay:2025}. Light NMSSM pseudoscalars and their $B$-physics implications have also been widely investigated~\cite{Hiller:2004,DomingoEllwanger:2007,Domingo:2015}, while the related axionlike-particle case was revisited in Ref.~\cite{Gao:2025}. In contrast to models with tree-level flavor-changing neutral scalars, such as Ref.~\cite{He:2025}, we work with natural flavor conservation and a one-loop $b\to sS$ transition. The point of interest is therefore the quantitative regime in which the direct charged-Higgs trilinear dominates, rather than the existence of the interaction itself. This dominance refers to a signed perturbative amplitude decomposition at specified portal boundary conditions; it is not a boundary-independent observable.

Related light-mediator interpretations include Abdughani and Reyimuaji~\cite{Abdughani:2024}, who study light dark matter and mediator constraints, and Berezhnoy and Melikhov~\cite{Berezhnoy:2024}, who emphasize the complementary $K$ and $K^*$ channels. Hong, He and Li~\cite{Hong:2026} construct a 2HDM realization with flavor-changing neutral scalar interactions. Our natural-flavor-conserving construction instead isolates the known charged-scalar loop and the correlations among its direct trilinear and mixing contributions. The neutrino-portal completion below is not itself a novelty claim.

The relation to the N2HDM illustrates this distinction. For example, writing the N2HDM singlet as $\sigma=v_s+s$, its terms $\lambda_7|\Phi_1|^2\sigma^2/2+\lambda_8|\Phi_2|^2\sigma^2/2$ induce linear portal coefficients $\eta_1=\lambda_7v_s$ and $\eta_2=\lambda_8v_s$~\cite{Muhlleitner:2016}. The remaining scalar interactions need not coincide with those of the model considered here, but the possibility of independent singlet couplings is already established. Thus the portal operators and the underlying charged-Higgs loop are not new independently. What is established here is their quantitative combination in Type Y: the signed decomposition of the light-state flavor amplitude, its dependence on the second portal, and scalar-potential benchmarks subject to explicit vacuum and experimental checks. An experimentally allowed explanation of the Belle II excess would be a stronger claim and is not demonstrated by these calculations.

The paper is organized as follows. In Sec.~\ref{sec:model} we introduce the scalar potential and determine the light-state couplings. We calculate the $b\to sS$ amplitude and the exclusive $B$-meson rates in Sec.~\ref{sec:flavor}. The numerical results, together with their dependence on the portal couplings, are presented in Sec.~\ref{sec:results}. In Secs.~\ref{sec:rad} and \ref{sec:invisible} we examine radiative effects, vacuum stability, and invisible decays. We then discuss the relevant Belle and LHC searches in Sec.~\ref{sec:tests}, before concluding in Sec.~\ref{sec:conclusion}.

\section{The scalar sector}\label{sec:model}
We consider a CP-conserving 2HDM with two hypercharge-$1/2$ doublets $\Phi_1$ and $\Phi_2$, and add a real singlet $s$. We impose the usual softly broken $\Ztwo$ symmetry under which $\Phi_2\to-\Phi_2$, while $\Phi_1$ and $s$ are even. The most relevant terms of the scalar potential can be written as
\begin{align}
V={}&m_{11}^2|\Phi_1|^2+m_{22}^2|\Phi_2|^2
-m_{12}^2(\Phi_1^\dagger\Phi_2+\hcs)\notag\\
&+\frac{\lambda_1}{2}|\Phi_1|^4+\frac{\lambda_2}{2}|\Phi_2|^4
+\lambda_3|\Phi_1|^2|\Phi_2|^2\notag\\
&+\lambda_4|\Phi_1^\dagger\Phi_2|^2
+\frac{\lambda_5}{2}\big[(\Phi_1^\dagger\Phi_2)^2+\hcs\big]\notag\\
&+ts+\frac{m_{s0}^2}{2}s^2+\mu_3s^3+\frac{\lambda_s}{4}s^4\notag\\
&+s\big[\eta_1|\Phi_1|^2+\eta_2|\Phi_2|^2\big]
+s\eta_{12}(\Phi_1^\dagger\Phi_2+\hcs)\notag\\
&+\frac{s^2}{2}\big[\kappa_1|\Phi_1|^2+\kappa_2|\Phi_2|^2\big].\label{eq:potential}
\end{align}
Here $\eta_{1,2,12}$ are dimension-one couplings, whereas $\kappa_{1,2}$ are dimensionless. The interactions proportional to $\eta_1$ and $\eta_2$ preserve the doublet $\Ztwo$, while $\eta_{12}$ breaks it softly. In our central examples we impose $\eta_2=\eta_{12}=0$ at the reference scale $\mu_0=M$, where $M$ denotes the heavy-doublet mass. This choice defines a particular region of parameter space; it is not enforced by the symmetry. We choose $\langle s\rangle=0$, which fixes the singlet tadpole $t$, and take $\mu_3=0$ at the boundary scale.

To see how the singlet couples to the physical charged Higgs boson, we rotate to the Higgs basis,
\begin{equation}
\Phi_1=c_\beta H_1-s_\beta H_2,\qquad
\Phi_2=s_\beta H_1+c_\beta H_2,\label{eq:rotation}
\end{equation}
where $c_\beta=\cos\beta$, $s_\beta=\sin\beta$, and only $H_1$ acquires a VEV. In this basis the linear singlet interactions take the form $s[\mu_{11}|H_1|^2+\mu_{22}|H_2|^2+\mu_{12}(H_1^\dagger H_2+\hcs)]$, with
\begin{align}
\mu_{11}&=\eta_1c_\beta^2+\eta_2s_\beta^2+2\eta_{12}s_\beta c_\beta,\notag\\
\mu_{22}&=\eta_1s_\beta^2+\eta_2c_\beta^2-2\eta_{12}s_\beta c_\beta,\notag\\
\mu_{12}&=(\eta_2-\eta_1)s_\beta c_\beta+\eta_{12}(c_\beta^2-s_\beta^2).\label{eq:mu}
\end{align}
For the $\eta_1$ portal these expressions simplify to
\begin{equation}
(\mu_{11},\mu_{12},\mu_{22})
 =\frac{\eta_1}{1+\tb^2}(1,-\tb,\tb^2).\label{eq:hierarchy}
\end{equation}
For $\tb\gg1$, one obtains $\mu_{22}\simeq\eta_1$, $\mu_{12}\simeq-\eta_1/\tb$, and $\mu_{11}\simeq\eta_1/\tb^2$. Hence the coupling to the non-VEV doublet remains unsuppressed, while the term responsible for direct mixing with the SM-like Higgs is small. This hierarchy follows from the rotation to the Higgs basis once the boundary condition has been specified.

To keep the phenomenological discussion transparent, we adopt the simple heavy-doublet limit
\begin{equation}
\lambda_1=\lambda_2=\lambda_3=\frac{m_h^2}{v^2},\quad
\lambda_4=\lambda_5=0,\quad m_{12}^2=M^2s_\beta c_\beta.\label{eq:quartics}
\end{equation}
Before singlet mixing, these relations give exact doublet alignment and $m_H=m_A=m_{H^\pm}=M$. In the CP-even basis $(h_1,h_2,s)$, where $h_1$ and $h_2$ denote the neutral fluctuations of $H_1$ and $H_2$, respectively, the mass matrix is
\begin{equation}
\mathcal M^2=\begin{pmatrix}
m_h^2&0&v\mu_{11}\\0&M^2&v\mu_{12}\\
v\mu_{11}&v\mu_{12}&m_{ss}^2
\end{pmatrix},\label{eq:mass}
\end{equation}
The singlet diagonal mass can be fixed analytically by requiring a light eigenvalue $m_S^2$:
\begin{equation}
m_{ss}^2=m_S^2+\frac{(v\mu_{11})^2}{m_h^2-m_S^2}
+\frac{(v\mu_{12})^2}{M^2-m_S^2}.\label{eq:mss}
\end{equation}
Writing the light mass eigenstate as $S=a_1h_1+a_2h_2+a_3s$ with $a_3>0$, we find
\begin{equation}
a_1=-\frac{v\mu_{11}a_3}{m_h^2-m_S^2},\qquad
a_2=-\frac{v\mu_{12}a_3}{M^2-m_S^2}.\label{eq:mixing}
\end{equation}
where $a_3$ is fixed by normalization and is very close to unity at the benchmark points. For $\eta_1<0$, the signs are $a_1>0$ and $a_2<0$. These signs will be important when the different contributions to the scalar penguin are combined.

The same potential generates the trilinear interaction $V\supset C_{SHH}SH^+H^-$. In the aligned limit considered here, $C_{SHH}=a_1Z_3v+a_3\mu_{22}$, where $Z_3=m_h^2/v^2$. Following the vertex convention of Ref.~\cite{Arnan:2017lxi}, we write
\begin{equation}
\lambda_S=-\frac{C_{SHH}}{v},\qquad
\mu_S\equiv v\lambda_S=-C_{SHH}.\label{eq:trilinear}
\end{equation}
The relevant point is that the contribution proportional to $\mu_{22}$ is not suppressed by the mixing coefficient $a_1$. A singlet-like state can therefore have a small coupling to the observed Higgs while retaining a sizeable $SH^+H^-$ interaction.

We use the standard natural-flavor-conserving Yukawa assignments~\cite{Arnan:2017lxi}. The up-type factor is $\zeta_u=\cot\beta$; for Types II and Y, $\zeta_d=-\tb$, whereas for Types I and X, $\zeta_d=\cot\beta$. The charged-lepton factor is $\zeta_\ell=\cot\beta$ in Type Y, compared with $-\tb$ in Type II. The couplings of the light state to fermions, normalized to those of the SM Higgs, are $\xi_f^S=a_1+a_2\zeta_f$.

\section{Flavor matching and exclusive rates}\label{sec:flavor}
The effective interaction that produces the singlet in a $b\to s$ transition is
\begin{align}
\mathcal L_{\rm eff}&=g_S S\bar sP_Rb+\hcs,\notag\\
g_S&=-\frac{G_FV_{tb}V_{ts}^*m_bm_t^2}{2\sqrt2\pi^2v}\,K_S.\label{eq:effective}
\end{align}
where the CKM factors encode flavor violation, while $m_b$ provides the required chirality flip. Inserting the light-state couplings derived above into the one-loop matching of Ref.~\cite{Arnan:2017lxi}, we obtain
\begin{equation}
K_S=g_1a_1+g_2a_2-\frac{2v^2}{m_W^2}g_0\lambda_S.\label{eq:K}
\end{equation}
The first term contains the contribution associated with the SM-like component of $S$, the second is proportional to its heavy-doublet component, and the last corresponds to direct emission from the $H^+H^-$ line. Since the branching fraction depends on $|K_S|^2$, their relative signs are essential: the contributions cannot be treated as independent rates.

\begin{figure}[t]
\centering
\includegraphics[width=0.96\columnwidth]{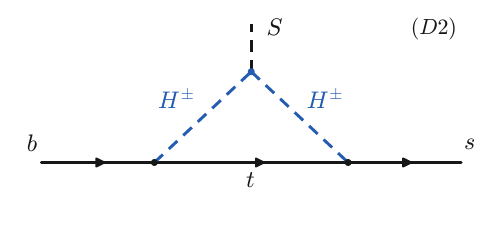}
\caption{Direct emission of $S$ through the $SH^+H^-$ trilinear interaction. This is diagram (D2) in Fig.~\ref{fig:unitary_penguins}, which generates the term proportional to $g_0\lambda_S$ in Eq.~\eqref{eq:K}.}
\label{fig:direct_penguin}
\end{figure}

The direct charged-Higgs contribution in Eq.~\eqref{eq:K} arises from the diagram shown in Fig.~\ref{fig:direct_penguin}, in which $S$ is emitted from the internal charged-scalar line. The other penguin and external-leg diagrams are shown in Fig.~\ref{fig:unitary_penguins} of Appendix~\ref{app:matching}.

For later use, we give the loop function multiplying the direct trilinear. Defining $x_t=m_t^2/m_W^2$, $x_H=M^2/m_W^2$, and $d=x_H-x_t$, it reads
\begin{align}
g_0=\frac{1}{4d}\bigg\{&\zeta_d\zeta_u\left[\frac{x_t}{d}\ln\frac{x_H}{x_t}-1\right]\notag\\
&+\zeta_u^2\left[\frac{x_t^2}{2d^2}\ln\frac{x_H}{x_t}
+\frac{x_H-3x_t}{4d}\right]\bigg\}.\label{eq:g0}
\end{align}
The explicit expressions for the loop functions $g_1$ and $g_2$ are given in Appendix~\ref{app:matching}, while the auxiliary functions $f_1,\ldots,f_7$ are defined in Eqs.~(101)--(107) of Ref.~\cite{Arnan:2017lxi}. We evaluate all three loop functions from Eqs.~(98)--(107) of Appendix C in Ref.~\cite{Arnan:2017lxi}, using the real Yukawa factors and the full finite-$m_W$ expressions. The loop functions are evaluated independently of the benchmark fits. In Type Y, $\zeta_u\zeta_d=-1$, so the first term of $g_0$ survives at large $\tb$, while the explicitly $\zeta_u^2$ term is suppressed. This is precisely the behavior needed for the charged-Higgs interaction to dominate while the ordinary $S$--$h$ mixing decreases. In Types I and X, both Yukawa products scale as $\cot^2\beta$, and the same enhancement is absent.

The matching in Eq.~\eqref{eq:K} uses the established finite scalar-penguin functions of Ref.~\cite{Arnan:2017lxi}, with the $SH^+H^-$ vertex sign fixed by Eq.~\eqref{eq:trilinear}. The underlying diagrams include scalar emission from internal fermion and scalar lines and external-leg contributions. In the natural-flavor-conserving types the ultraviolet pole proportional to $(1+\zeta_u\zeta_d)(\zeta_u-\zeta_d)$ cancels. Appendix~\ref{app:matching} gives a check of the direct loop against a finite parameter integral.

We next translate the quark-level interaction into exclusive $B$-meson decays. The hadronic matrix element for $B\to K$ involves the scalar form factor $f_0(q^2)$, while the $B\to K^*$ channel involves $A_0(q^2)$. Neglecting $m_s$ in the kinematic and chiral factors, the two-body widths are
\begin{align}
\Gamma(B^+\to K^+S)
&=\frac{|g_S|^2}{64\pi m_{B^+}^3}
\left(\frac{m_{B^+}^2-m_{K^+}^2}{m_b}\right)^2
f_0^2(m_S^2)\notag\\[-2pt]
&\hspace{13mm}\times\lambda_K^{1/2}(m_{B^+}^2,m_{K^+}^2,m_S^2),\label{eq:rateK}\\
\Gamma(B^0\to K^{*0}S)
&=\frac{|g_S|^2A_0^2(m_S^2)}{64\pi m_{B^0}^3m_b^2}
\lambda_K^{3/2}(m_{B^0}^2,m_{K^{*0}}^2,m_S^2),\label{eq:rateKstar}
\end{align}
Here $\lambda_K(a,b,c)=a^2+b^2+c^2-2ab-2ac-2bc$ is the K\"all\'en function. The $K$ final state probes the scalar current, while $K^*$ probes its pseudoscalar counterpart, and the additional power of $\lambda_K$ in the latter comes from the vector-meson polarization sum.

For completeness, we give the explicit parameterizations of the two form factors entering Eqs.~\eqref{eq:rateK} and \eqref{eq:rateKstar}. The scalar form factor $f_0(q^2)$ is expressed in terms of a truncated $z$-expansion~\cite{HPQCD:2023},
\begin{align*}
f_0(q^2)&=\frac{\mathcal{L}(b_0+b_1z+b_2z^2)}{1-q^2/M_0^2},\\
z(q^2)&=\frac{\sqrt{t_+-q^2}-\sqrt{t_+}}{\sqrt{t_+-q^2}+\sqrt{t_+}},
\end{align*}
where $t_+=(m_{B^+}+m_{K^+})^2$. Following Table~V of Ref.~\cite{HPQCD:2023}, we take the central values $b_0=0.2545$, $b_1=0.210$, $b_2=0.020$, $\mathcal{L}=1.304$, and $M_0=5.729495\gev$. For the axial form factor, we adopt the two-pole parameterization of Ball and Zwicky~\cite{Ball:2004rg},
\begin{equation*}
A_0(q^2)=\frac{r_1}{1-q^2/m_R^2}+\frac{r_2}{1-q^2/m_{\rm fit}^2},
\end{equation*}
with $r_1=1.364$, $r_2=-0.990$, $m_R=5.37\gev$, and $m_{\rm fit}^2=36.78\,\mathrm{GeV}^2$. The first pole corresponds to the pseudoscalar $B_s$ resonance, while the second is an effective pole accounting for the remaining contributions to the form factor.

For $B\to K$ we use the lattice-QCD scalar form factor of Parrott, Bouchard, and Davies~\cite{HPQCD:2023}, reconstructed from their physical-point $z$-expansion coefficients and covariance; the older Ball--Zwicky form factor~\cite{Ball:2004ye} is a legacy comparison. We checked the scalar coefficients and correlations against Table~V of Ref.~\cite{HPQCD:2023} and corrected a negligible sign transcription in the correlation between the scalar pole mass and the factor $\mathcal L$. The lattice result uses isospin-symmetric QCD, whereas our kinematic masses are those of the charged mesons; this small isospin/kinematic difference is not included as a separate uncertainty. For $B\to K^*$ we retain the Ball--Zwicky $A_0$ parameterization~\cite{Ball:2004rg}; its full $q^2$-dependent error covariance has not been reconstructed. Taking $|V_{tb}V_{ts}^*|=0.0405$ and $\overline m_t(m_t)=163\gev$, we define an effective amplitude parameter by
\begin{equation}
\Teff=-\frac43K_S,\qquad
\BR(B^+\to K^+S)=\BR_{\rm portal}(m_S)\Teff^2,\label{eq:theta}
\end{equation}
For $m_S=2.1\gev$, corresponding to $q^2=4.41\,\mathrm{GeV}^2$, the lattice result is $f_0=0.372\pm0.010$. Substituting the lattice form factor into Eq.~\eqref{eq:rateK} and requiring the reference branching fraction of $9.2\times10^{-6}$ with $P_{\rm inv}=1$, we obtain the following values, with uncertainties propagated from the correlated lattice form-factor parameters of Ref.~\cite{HPQCD:2023}:
\begin{equation}
\BR_{\rm portal}=0.386\pm0.021,\qquad
|\Teff|=(4.88\pm0.14)\times10^{-3},\label{eq:HPQCDnormalization}
\end{equation}
where the quoted errors are \emph{only} the $B\to K$ form-factor contribution; the experimental target rate, CKM inputs, top-mass scheme, and higher-order matching are not varied. The benchmarks below refit the central value, with $P_{\rm inv}=1$. At fixed short-distance normalization, the form factor gives $\delta\BR_{\rm portal}/\BR_{\rm portal}\simeq5.5\%$ and $\delta|\Teff|/|\Teff|\simeq2.8\%$. These are correlated input uncertainties and must not be conflated with the experimental rate uncertainty or with the uncertainty of the one-loop matching. The parameter $\Teff$ measures the full flavor amplitude and must not be identified with the singlet--Higgs overlap $a_1$. In the SM-like portal limit, where $g_1=-3/4$ and the other contributions vanish, the usual mixing normalization is recovered.

The same interaction also predicts the ratio of $B\to K^*S$ to $B\to KS$. Including the different charged and neutral $B$ lifetimes, we find
\begin{equation}
R_{K^*/K}\equiv\frac{\BR(B^0\to K^{*0}S)}{\BR(B^+\to K^+S)}
\simeq1.04\quad(m_S=2.1\gev),\label{eq:ratio}
\end{equation}
The short-distance coefficient cancels from this ratio. The value $1.04$ uses the 2023 lattice $B\to K$ scalar form factor together with the \emph{older} $B\to K^*$ input and is not a precision prediction. Ball and Zwicky quote $A_0^{B\to K^*}(0)=0.374\pm0.033$~\cite{Ball:2004rg}. If its relative normalization uncertainty is held fixed along the published central $q^2$ shape, and the independent HPQCD covariance is propagated, one obtains the illustrative \emph{normalization-only} estimate
\begin{equation}
R_{K^*/K}\simeq 1.04\pm0.19\quad\text{(input normalizations only)}.\label{eq:Rpartialerror}
\end{equation}
The separate contributions are approximately $0.18$ from the $A_0(0)$ normalization and $0.06$ from the $f_0$ covariance, combined in quadrature. This estimate does \emph{not} include an independent assessment of the $A_0(q^2)$ shape, systematic correlations, or higher-order hadronic effects. In general $R_{K^*/K}\propto A_0^2/f_0^2$; a complete uncertainty requires a consistent $q^2$-dependent $A_0$ covariance. The ratio probes the chirality of the scalar quark current, not the charged-Higgs loop itself: a conventional Higgs portal producing the same $\bar sP_Rb$ operator gives the same ratio, whereas a left-handed contribution or a different mediator can modify it~\cite{Kachanovich:2020,Berezhnoy:2025}.

\section{Phenomenological results}\label{sec:results}
We now examine the parameter space of the model and the origin of the flavor amplitude. Unless stated otherwise, we set $m_S=2.1\gev$, $m_\chi=0.3\gev$, $y_\chi=0.1$, $\lambda_s=0.1$, and $\kappa_1=\kappa_2=10^{-4}$. We impose $\eta_2=\eta_{12}=0$ at $\mu_0=M$ and determine $\eta_1$ by requiring the full amplitude of Eq.~\eqref{eq:K} to reproduce the reference two-body rate. The dark-sector interpretation is discussed in Sec.~\ref{sec:invisible}.

\subsection{The charged-Higgs contribution}
\begin{figure*}[t]
\centering\includegraphics[width=\textwidth]{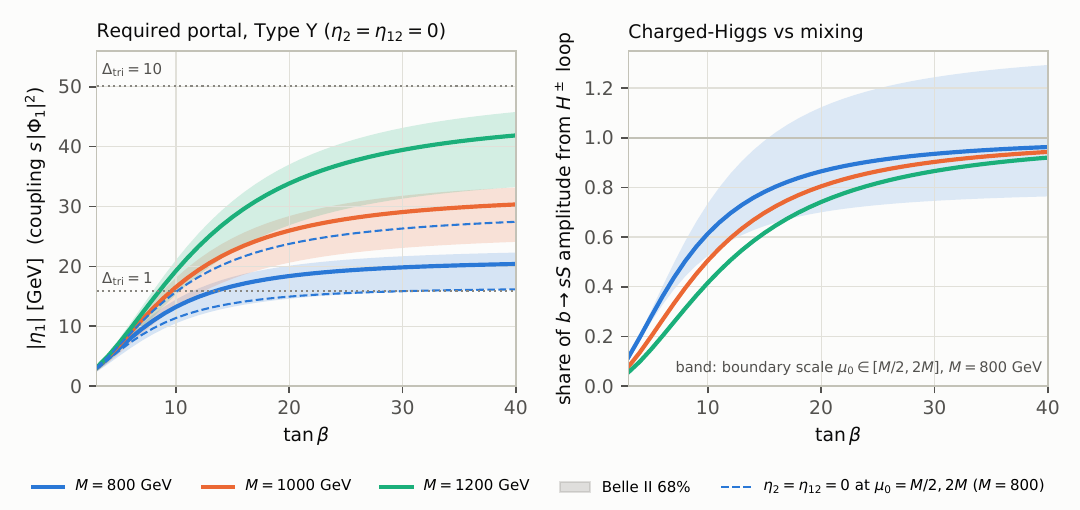}
\caption{The symmetry-preserving $\eta_1$ portal in Type Y at $m_S=2.1\gev$. Left: $|\eta_1|$ required by the nominal two-body rate, for $M=800$ (blue), $1000$ (orange), and $1200\gev$ (green). Solid curves use $\mu_0=M$; colored bands propagate the Belle II 68\% rate interval. Blue dashed curves instead impose the portal boundary condition at $M/2$ or $2M$ for $M=800\gev$. Dotted horizontal lines mark $\Delta_{\rm tri}=1,10$, using $|\mu_{22}|\simeq|\eta_1|$. Right: signed charged-Higgs share of the amplitude. Its shaded blue band varies the portal boundary scale at $800\gev$ and is not an experimental confidence interval or a perturbative uncertainty band. The origins of the saturation, mass ordering, and possible shares above one are explained in Sec.~\ref{sec:results}.}\label{fig:portal}
\end{figure*}

We begin by studying the dependence on $\tb$ and the heavy scalar mass. Figure~\ref{fig:portal} (left) shows the value of $|\eta_1|$ required to reproduce $\BR(B^+\to K^+S)\Pinv=9.2\times10^{-6}$ for $M=800$, $1000$, and $1200\gev$. We find that the required coupling initially increases with $\tb$, since the mixing-induced part of the amplitude becomes smaller. At sufficiently large $\tb$, the direct charged-Higgs term takes over, and $|\eta_1|$ approaches an approximately constant value. For $M=800\gev$ this value is of order $20\gev$. Increasing $M$ suppresses the loop and requires a larger portal coupling. The colored bands use the external $68\%$ interval $\BR(B^+\to K^+X)P_{\rm inv}\in[5.8,11.0]\times10^{-6}$~\cite{Gartner:2026}.

We quantify the relative importance of the direct charged-Higgs diagram in Fig.~\ref{fig:direct_penguin} at the central convention $\mu_R=\mu_0=M$ by the signed amplitude fraction
\begin{equation}
f_{H^\pm}=\frac{K_{H^\pm}}{K_S},\qquad
K_{H^\pm}=-\frac{2v^2}{m_W^2}g_0\lambda_S.\label{eq:share}
\end{equation}
As shown in the right panel of Fig.~\ref{fig:portal}, this fraction increases with $\tb$ and approaches unity as the mixing contributions become subleading. For $M=800$, $1000$, and $1200\gev$, respectively, the direct term reaches half of the full amplitude at $\tb\simeq7.9$, $9.9$, and $11.8$, and reaches $75\%$ at $\tb\simeq13.7$, $17.1$, and $20.5$. These crossings characterize the dynamics of the specified portal; they are not experimental exclusions.

It is useful to distinguish the two types of bands in Fig.~\ref{fig:portal}. The bands surrounding the solid curves on the left arise from the external Belle II rate interval. The dashed blue curves, and the blue envelope on the right, instead correspond to imposing $\eta_2=\eta_{12}=0$ at $\mu_0=M/2$ or $2M$ and evolving the couplings to a common scale. These are different boundary conditions, rather than a renormalization-scale uncertainty in a fixed model. A separate fixed-boundary RG-consistent $\mu_R$ calculation is given in Table~\ref{tab:RGfixed}; it exhibits much less variation. Because Eq.~\eqref{eq:share} is a ratio of signed amplitudes, $f_{H^\pm}$ can exceed one when the remaining terms interfere destructively. It should therefore not be interpreted as a probability.

Three illustrative points are presented in Table~\ref{tab:benchmarks}. For BP1, $M=800\gev$ and $\tb=15$, we find $\mu_S\simeq16.5\gev$ and a charged-Higgs contribution of $78.2\%$ to the total amplitude. Increasing $\tb$ to 20 gives BP2, for which $\mu_S\simeq18.3\gev$ and the charged-Higgs share is $86.5\%$; the $a_1$ and $a_2$ terms account for approximately $12.8\%$ and $0.8\%$. BP3 illustrates the heavier $M=1\,\mathrm{TeV}$ case and requires a larger portal. All three reproduce the chosen reference rate, but this condition by itself does not establish their compatibility with LHC searches. BP1 is our principal phenomenological benchmark, while BP2 illustrates the stronger direct-amplitude dominance and the associated collider tension. BP3 provides a heavier comparison; BP4 is used additionally in the collider study.
\begin{table*}[t]
\caption{Representative Type-Y benchmarks at the central portal boundary condition. All use $\eta_2=\eta_{12}=0$ and reproduce $\BR(B^+\to K^+S)\Pinv=9.2\times10^{-6}$. The quantity $\Delta$ is the heavy-threshold diagnostic of Eq.~\eqref{eq:Delta}; $f_{H^\pm}$ is an amplitude share, not a branching fraction. The channel-specific collider comparisons and BP2 tension are given in Sec.~\ref{sec:collider}; global viability is not established.}\label{tab:benchmarks}
\centering\begin{tabular}{lrrrrrrr}\toprule
Point&$M$ [GeV]&$\tb$&$\eta_1$ [GeV]&$a_1$&$a_2$&$f_{H^\pm}$&$\Delta$\\\midrule
BP1&800&15&$-16.68$&$1.16\times10^{-3}$&$-4.26\times10^{-4}$&0.782&1.54\\
BP2&800&20&$-18.38$&$7.20\times10^{-4}$&$-3.53\times10^{-4}$&0.865&1.78\\
BP3&1000&20&$-25.97$&$1.02\times10^{-3}$&$-3.19\times10^{-4}$&0.804&3.36\\\bottomrule
\end{tabular}
\end{table*}

\subsection{Interference between the two production mechanisms}
\begin{figure}[t]
\centering\includegraphics[width=\columnwidth]{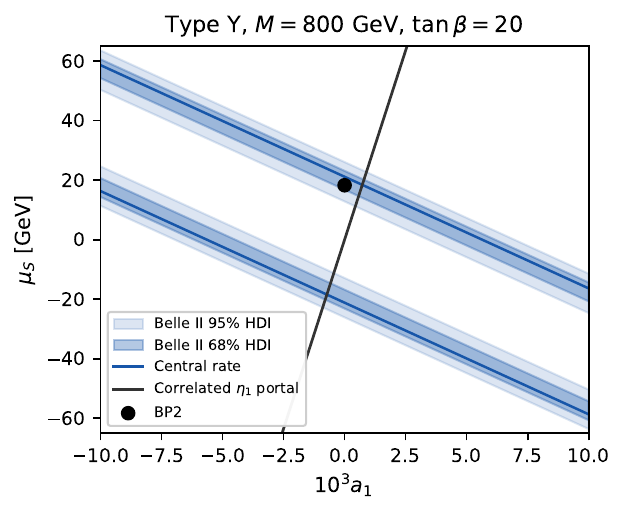}
\caption{Interference in the $(a_1,\mu_S)$ plane for $M=800\gev$ and $\tb=20$, with $a_2=0$ for the bands. The bands propagate the marginal $68\%$ and $95\%$ highest-density rate intervals of Ref.~\cite{Gartner:2026}, Table II, for $\Gamma_X=0.1\gev$ (respectively $[5.8,11.0]$ and $[3.4,14.0]$ in units of $10^{-6}$). The black line is the correlated portal trajectory; BP2 includes its nonzero $a_2$.}\label{fig:interference}
\end{figure}

The flavor amplitude contains interference between the mixing-induced contributions (the first two terms in Eq.~\eqref{eq:K}) and the direct trilinear contribution (the last term in Eq.~\eqref{eq:K}). To illustrate it, Fig.~\ref{fig:interference} shows the $(a_1,\mu_S)$ plane for $M=800\gev$ and $\tb=20$. The colored bands are evaluated in the illustrative $a_2=0$ limit. Since $K_S$ is linear in $a_1$ and $\mu_S$, a fixed branching fraction corresponds to two nearly straight branches, with $\Teff=\pm4.88\times10^{-3}$. The negative slope simply reflects the compensation between the two contributions: a larger mixing amplitude requires a smaller trilinear contribution to maintain the same total rate. The branching fraction alone cannot distinguish the two signs of the full amplitude.

The black line in Fig.~\ref{fig:interference} shows how $a_1$ and $\mu_S$ vary with $\eta_1$ for fixed $M$ and $\tan\beta$. Since both quantities originate from the same portal coupling, they are correlated through Eqs.~\eqref{eq:hierarchy}, \eqref{eq:mixing}, and \eqref{eq:trilinear}, rather than being independent parameters. It is not an independently chosen trajectory, since both couplings originate from the same parameter. Its intersection with the positive-amplitude branch lies close to BP2. The marked benchmark includes the nonzero $a_2$ contribution, whereas the displayed two-dimensional bands neglect it; its contribution at BP2 is below one percent, so the figure captures the leading interference structure without being a full three-parameter fit.

The boundary envelope in Fig.~\ref{fig:portal} compares distinct portal boundary conditions, $\mu_0=M/2$ and $2M$, evaluated at a common renormalization scale. The resulting change in the singlet--Higgs mixing parameter is comparable in magnitude to the central BP2 tree-level value, but \emph{it is not} the renormalization-scale variation of the physical amplitude for fixed boundary inputs. After refitting the reference rate at each boundary scale, we obtain $f_{H^\pm}\simeq0.70$--$1.12$ for BP2 and $0.64$--$0.99$ for BP1. The fraction therefore depends on where the portal hierarchy is imposed. The RG-consistent evaluation at a fixed boundary condition is discussed separately in Sec.~\ref{sec:rad} and Table~\ref{tab:RGfixed}.

\subsection{Dependence on the singlet mass}
\begin{figure*}[t]
\centering\includegraphics[width=\textwidth]{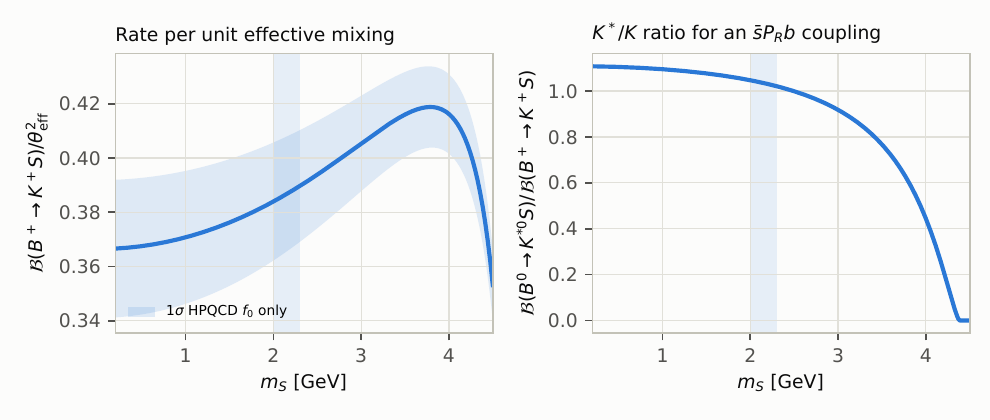}
\caption{Exclusive-decay kinematics for a right-handed scalar interaction. Left: $\BR(B^+\to K^+S)/\Teff^2$ with the HPQCD 2023 scalar form factor and the top-mass convention used in the calculation. The pale blue envelope on the left is the propagated $1\sigma$ lattice-$f_0$ error only. Right: the ratio $\BR(B^0\to K^{*0}S)/\BR(B^+\to K^+S)$ using that $B\to K$ form factor and the legacy Ball--Zwicky $B\to K^*$ $A_0$ input; its hadronic uncertainty is not fully quantified. The pale vertical bands mark the Belle II preferred mass region used for orientation. The different endpoint behavior follows from the $\lambda_K^{1/2}$ and $\lambda_K^{3/2}$ factors in Eqs.~\eqref{eq:rateK} and \eqref{eq:rateKstar}. Neither curve is a discriminator between UV models that produce the same $\bar sP_Rb$ operator.}\label{fig:mass}
\end{figure*}

We next examine the two-body kinematics. The left panel of Fig.~\ref{fig:mass} shows $\BR(B^+\to K^+S)/\Teff^2$ as a function of $m_S$. The rate per unit effective coupling initially increases because the scalar form factor grows with $q^2$, until the reduction in available phase space becomes dominant near the endpoint. The shaded region indicates the preferred mass interval of the external narrow-resonance fit and is not a likelihood obtained by our model scan.

The right panel of Fig.~\ref{fig:mass} shows $R_{K^*/K}$. At $m_S=2.1\gev$ the ratio is close to unity, whereas it decreases near the $K^*$ endpoint as expected from the $\lambda_K^{3/2}$ dependence in Eq.~\eqref{eq:rateKstar}. Normalizing to the target $B^+\to K^+S$ rate and retaining the older $A_0$ input, we obtain the illustrative $\BR(B^0\to K^{*0}S)\simeq9.6\times10^{-6}$. This is a correlated test of the effective scalar operator, not a discriminator between ultraviolet models producing the same quark-current structure; a precision comparison requires an updated $B\to K^*$ form-factor analysis.

\subsection{The zero-mixing limit}
It is instructive to isolate the direct trilinear by setting $a_1=a_2=0$ at tree level. This is not the limit of an $\eta_1$-only portal at finite $\tb$: the pure Higgs-basis portal $\mu_{22}s|H_2|^2$ requires all three original-basis coefficients to obey
\begin{equation}
\eta_1=\mu_{22}s_\beta^2,\quad \eta_2=\mu_{22}c_\beta^2,\quad
\eta_{12}=-\mu_{22}s_\beta c_\beta ,\label{eq:pureportal}
\end{equation}
which implies that $\eta_2=\eta_1\cot^2\beta$ and $\eta_{12}=-\eta_1\cot\beta$. Both portal couplings are therefore needed to simultaneously eliminate the mixing of the singlet with the SM-like Higgs and the heavy neutral Higgs while maintaining a nonzero $SH^+H^-$ interaction. For $\tan\beta=20$, this requires $\eta_2/\eta_1=0.25\%$. As we will see in Sec.~\ref{sec:rad}, even if $\eta_2$ is initially set to zero, its radiative generation through Eq.~\eqref{eq:eta2beta} over a factor of two in the renormalization scale gives $|\delta\eta_2/\eta_1|\simeq0.45\%$. The radiative correction is thus comparable in magnitude to the portal coupling required to cancel the tree-level mixing, illustrating the sensitivity of the zero-mixing conditions to quantum corrections. Nevertheless, this limit is useful because it allows us to study scalar production exclusively through the charged-Higgs penguin, independently of the mixing contributions present in BP1--BP3.

\begin{figure}[t]
\centering\includegraphics[width=\columnwidth]{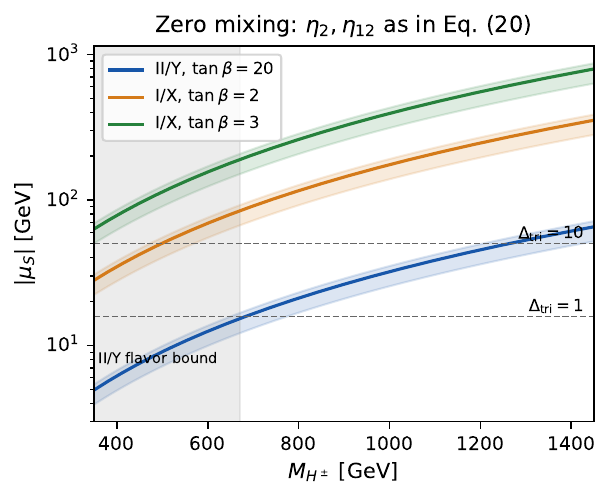}
\caption{Required trilinear in the tree-level zero-mixing limit, $a_1=a_2=0$, with the correlated portals of Eq.~\eqref{eq:pureportal}. Blue: the Type-II/Y quark sector at $\tb=20$. Orange and green: Types I/X at $\tb=2$ and 3. Solid curves reproduce the central rate and the bands propagate the external $68\%$ marginal rate interval. Horizontal dashed lines correspond to trilinear-only heavy-threshold ratios of one and ten. The gray region shows the updated $M<670\gev$ Type-II $b\to s\gamma$ bound~\cite{Misiak:2026}, applicable to the Type-Y quark sector; it is not a combined flavor-and-collider exclusion. The large separation of the curves is explained by their different Yukawa products.}\label{fig:direct}
\end{figure}

Figure~\ref{fig:direct} shows the magnitude of $\mu_S$ needed to reproduce the reference rate as $M$ is varied. For the Type-II/Y quark sector, a relatively small trilinear is sufficient, whereas the Type-I/X examples require considerably larger couplings. The difference follows directly from Eq.~\eqref{eq:g0}: the $\zeta_u\zeta_d$ term remains finite for Types II/Y but scales as $\cot^2\beta$ in Types I/X. Consequently, the required Type-I/X trilinear grows approximately as $\tb^2$ at fixed mass. All three curves rise with $M$ because of the suppression of the heavy charged-scalar loop.

The horizontal reference lines in Fig.~\ref{fig:direct} indicate the size of the trilinear contribution to the heavy-threshold sensitivity discussed in Sec.~\ref{sec:rad}. They do not include the quartic threshold. The gray region denotes the updated Type-II/Y radiative-$B$ reference bound; the unshaded region is not a combined allowed region. The main lesson of Fig.~\ref{fig:direct}, together with Fig.~\ref{fig:portal}, is that the Type-Y Yukawa structure permits a sizeable $b\to sS$ amplitude without a trilinear of hundreds of GeV.

\subsection{Sensitivity to the $\eta_{2}$ portal}\label{sec:etasensitivity}
So far we have imposed $\eta_2=0$ at the matching scale. Since this condition is not protected by the doublet symmetry, it is important to study how the result changes when the second portal is turned on. Defining $r=\eta_2/\eta_1$ and keeping $\eta_{12}=0$, we obtain from Eq.~\eqref{eq:mu}
\begin{equation}
\mu_{11}=\eta_1\frac{1+r\tb^2}{1+\tb^2},\qquad
\frac{a_1(r)}{a_1(0)}\simeq1+r\tb^2,\label{eq:rsensitivity}
\end{equation}
For BP2, $\tb=20$, and therefore the enhancement of the mixing term at fixed $\eta_1$ is $1+400r$. Therefore, even a small $r$ can appreciably modify the relative contributions to the penguin diagram. On the other hand, the total rate need not change in the same way if $\eta_1$ is readjusted. We consequently show both the fixed-$\eta_1$ predictions and those obtained after refitting the central $B\to KS$ rate in Table~\ref{tab:etasensitivity}. In both cases the singlet diagonal mass is chosen to keep $m_S$ unchanged.

\begin{table*}[t]\centering
\caption{Sensitivity to a positive second portal at the BP2 mass and $\tan\beta$, with $\eta_{12}=0$ and $\mu_0=M$. The fixed-coupling columns use the refitted central $\eta_1=-18.383370\gev$ with the HPQCD input. The refitted columns impose the same $9.2\times10^{-6}$ production rate with $\Pinv=1$. The amplitude share is identical in the two columns at this order, as the common eigenvector normalization cancels. The $r=1\%$ refitted example has a separate tree-level stationary-point classification; the deformations are not an experimentally allowed-region scan.}\label{tab:etasensitivity}
\begin{ruledtabular}\begin{tabular}{rccccc}
$r$ [\%]&$10^3a_1$ (fixed)&$10^3\Teff$ (fixed)&$f_{H^\pm}$&$\eta_1$ [GeV] (refit)&$10^3a_1$ (refit)\\
0 & 0.7197 & 4.8836 & 0.8647 & $-18.3834$ & 0.7197 \\
0.25 & 1.4395 & 5.4963 & 0.7664 & $-16.3343$ & 1.2790 \\
1 & 3.5986 & 7.3342 & 0.5700 & $-12.2410$ & 2.3962 \\
10 & 29.4962 & 29.3768 & 0.1293 & $-3.0548$ & 4.9035 \\
\end{tabular}\end{ruledtabular}
\end{table*}

\begin{figure}[t]\centering
\includegraphics[width=\columnwidth]{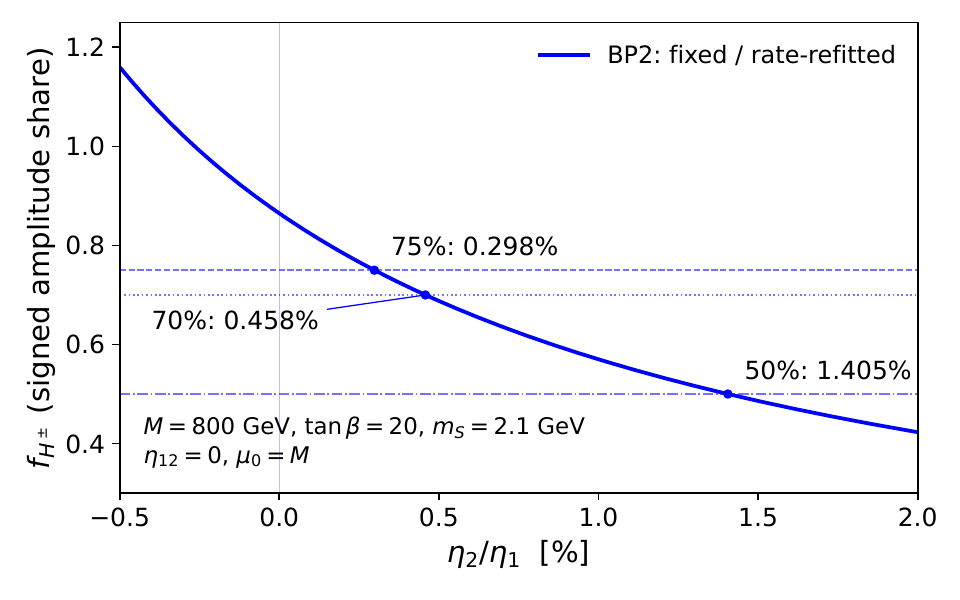}
\caption{Second-portal sensitivity at the BP2 masses and $\tan\beta$, with $\eta_{12}=0$. The blue curve is $f_{H^\pm}(r)$; horizontal lines mark the explicitly chosen $75\%$, $70\%$, and $50\%$ criteria. The same curve applies before and after a rate refit because every amplitude component has the common factor $\eta_1a_3$ at fixed $r$. Shares above one reflect destructive interference.}\label{fig:eta}
\end{figure}

The resulting charged-Higgs share is shown as a function of $r$ in Fig.~\ref{fig:eta}. We find that, for positive $r$ at BP2, $f_{H^\pm}$ remains above $75\%$, $70\%$, and $50\%$ for $r\lesssim0.298\%$, $0.458\%$, and $1.405\%$, respectively. These numbers follow from particular choices of what constitutes a dominant charged-Higgs amplitude; they are not general bounds on $\eta_2$. The corresponding $75\%$ thresholds for BP1 and BP3 are about $0.092\%$ and $0.096\%$. Negative $r$ leads to a different interference pattern: at $r=-1/\tb^2$ the tree-level mixing with $h_1$ vanishes, and beyond this cancellation the signed charged-Higgs share can exceed unity. Thus both the sign and the size of the second portal matter.

As an illustration, at $r=1\%$ we can refit the central rate with $\eta_1=-12.241\gev$, for which $a_1=2.3962\times10^{-3}$ and $f_{H^\pm}=0.57$. The resulting heavy-threshold diagnostic is $\Delta\simeq1.03$. Applying the same tree-level stationary-point classification gives the electroweak minimum together with a doublet-free saddle near $s=-35.76\gev$, without a degeneracy of the doublet mass matrix. The point has not been subjected to a new one-loop vacuum analysis or an experimental recast. Its role is to show that the signal rate can still be reproduced with a nonzero second portal, even though the direct charged-Higgs share is reduced.

\section{Radiative effects and vacuum stability}\label{sec:rad}
The small tree-level singlet mixing follows from the chosen portal hierarchy, but the coupling to the heavy doublet also generates radiative corrections. In the nearly degenerate heavy-multiplet limit, the four real degrees of freedom have a common field-dependent squared mass,
\begin{equation}
\mathscr M^2(s,h_1)=M^2+\mu_{22}s+\frac{\kappa_{22}}2s^2
+Z_3\left(vh_1+\frac{h_1^2}{2}\right),\label{eq:fieldmass}
\end{equation}
where $\kappa_{22}=\kappa_1s_\beta^2+\kappa_2c_\beta^2$. The corresponding leading Coleman--Weinberg potential in the $\MS$ scheme reads
\begin{equation}
V_1^{\rm heavy}=\frac{4\mathscr M^4}{64\pi^2}
\left[\ln\frac{\mathscr M^2}{\mu_R^2}-\frac32\right].\label{eq:CW}
\end{equation}
Differentiating this expression with respect to the singlet and the SM-like Higgs direction, we obtain, with $\ell_R=\ln(M^2/\mu_R^2)$,
\begin{align}
T_s&=\frac{\mu_{22}M^2}{8\pi^2}(\ell_R-1),\notag\\
\delta m_{ss}^2&=\frac{\mu_{22}^2\ell_R+\kappa_{22}M^2(\ell_R-1)}{8\pi^2},\notag\\
\delta m_{sh_1}^2&=\frac{\mu_{22}Z_3v}{8\pi^2}\ell_R.\label{eq:thresholds}
\end{align}
The singlet tadpole can be absorbed into $t$ to maintain $\langle s\rangle=0$, while the diagonal singlet mass is chosen to reproduce $m_S$. The leading heavy-threshold contribution to the mixing is then
\begin{equation}
a_1(\mu_R)\simeq-
\frac{v\mu_{11}(\mu_R)+\delta m_{sh_1}^2(\mu_R)}{m_h^2-m_S^2}.\label{eq:loopmix}
\end{equation}
The explicit threshold term is proportional to $\mu_{22}$, not the suppressed $\mu_{11}$. For BP2, the renormalized tree term at $\mu_R=M$ is $v\mu_{11}\simeq-11.3\gev^2$, whereas $\delta m^2_{sh_1}\simeq\mp20.5\gev^2$ at $\mu_R=M/2$ and $2M$. These individually large terms are scale-dependent: neither should be identified on its own with the physical mixing. At the order retained, the relevant mixing entry is their RG-consistent sum in Eq.~\eqref{eq:loopmix}. The boundary envelope in Fig.~\ref{fig:portal}, by contrast, compares different \emph{portal boundary conditions}, not these separate terms.

The tree-level and one-loop contributions to the mixing in Eq.~\eqref{eq:loopmix} depend on the renormalization scale $\mu_R$. The leading heavy-multiplet contribution to the running of $\mu_{11}$ is
$\dd\mu_{11}/\dd\ln\mu_R=4Z_3\mu_{22}/(16\pi^2)$.
Integrating this equation from the boundary scale $\mu_0=M$, and neglecting the running of parameters within terms already of one-loop order, we obtain
\begin{align}
&\mu_{11}(\mu_R)=\mu_{11}(M)+\frac{4Z_3\mu_{22}}{16\pi^2}\ln\frac{\mu_R}{M},\notag\\
& v\mu_{11}+\delta m_{sh_1}^2
=v\mu_{11}(M)+\frac{4vZ_3\mu_{22}}{16\pi^2}\ln\frac{\mu_R}{M}\notag\\
&\quad-\frac{4vZ_3\mu_{22}}{16\pi^2}\ln\frac{\mu_R}{M} =v\mu_{11}(M),\notag\\
&\frac{\dd}{\dd\ln\mu_R}\left[v\mu_{11}+\delta m_{sh_1}^2\right]
=\mathcal O(\text{higher orders}).
\label{eq:RGcancellation}
\end{align}
Thus, the explicit logarithm in the one-loop correction of Eq.~\eqref{eq:thresholds} cancels against the logarithm generated by the RG evolution of $\mu_{11}$. The resulting mixing is therefore independent of the renormalization scale to the order considered here.

For BP2, the running tree contribution $v\mu_{11}(\mu_R)$ changes from $+9.23$ to $-31.80\gev^2$ as $\mu_R$ moves from $M/2$ to $2M$, whereas the explicit heavy threshold changes from $-20.51$ to $+20.51\gev^2$; their sum is $-11.29\gev^2$ at all three scales to this leading-log accuracy. Adding the threshold to a \emph{fixed} renormalized tree term while varying $\mu_R$ would spuriously magnify the mixing. The combination in Eq.~\eqref{eq:loopmix} is the scale-consistent effective mass-matrix entry within the stated approximation; a complete gauge-independent pole-mixing determination would require the additional self-energy and higher-order contributions not computed here.

We therefore evolve the scalar trilinears and $\tan\beta$ consistently from the \emph{same} boundary input at $\mu_0=M$ and evaluate the heavy-loop threshold at $\mu_R$. Table~\ref{tab:RGfixed} displays the resulting $\Teff$ and $f_{H^\pm}$ for the three principal benchmarks. The signed charged-Higgs share spans at most about $0.6$ percentage points over $M/2\leq\mu_R\leq2M$, rather than falling to $60$--$65\%$ through an inconsistent fixed-portal logarithm. The total amplitude varies by at most approximately $0.6\%$ among these benchmarks. This is a consistency check \emph{within the leading heavy-multiplet threshold plus one-loop portal-running approximation}, not a full renormalization-scale uncertainty on a complete NLO $b\to sS$ amplitude. In particular, finite electroweak and QCD matching, higher-order light--heavy mixing, and operator-renormalization effects are not all included. The direct-diagram share is a signed, convention-dependent perturbative decomposition, not a separately observable rate.
\begin{table*}[t]
\caption{Fixed-boundary RG audit at $\mu_0=M$, using the \emph{same} lattice-refitted benchmark coupling $\eta_1(M)$ at each $\mu_R$. The RG-evolved portals and explicit heavy-loop mixing are combined before evaluating $\Teff$ and the signed trilinear share. This table is distinct from the \emph{different-boundary-condition} envelope in Fig.~\ref{fig:portal}. It is not a complete NLO scale uncertainty.}\label{tab:RGfixed}
\centering\begin{ruledtabular}\begin{tabular}{lrrrr}
Point & $\mu_R/M$ & $10^3\Teff$ & $100f_{H^\pm}$ & $\delta\Teff/\Teff(M)$ [\%] \\
\midrule
BP1 & 0.5 & 4.87976 & 78.36 & $-0.079$ \\
BP1 & 1 & 4.88364 & 78.21 & $0$ \\
BP1 & 2 & 4.90516 & 77.78 & $+0.441$ \\
BP2 & 0.5 & 4.88284 & 86.49 & $-0.016$ \\
BP2 & 1 & 4.88364 & 86.47 & $0$ \\
BP2 & 2 & 4.90274 & 86.12 & $+0.391$ \\
BP3 & 0.5 & 4.88240 & 80.47 & $-0.025$ \\
BP3 & 1 & 4.88364 & 80.44 & $0$ \\
BP3 & 2 & 4.91189 & 79.96 & $+0.578$ \\
\end{tabular}\end{ruledtabular}
\end{table*}
We retain an indicative matching-level uncertainty of order $15\%$ on the amplitude, motivated primarily by the top-mass convention and uncomputed higher-order corrections; it is not a statistically derived error bar. The lattice $B\to K$ form-factor contribution to the amplitude is separately $2.8\%$ at $m_S=2.1\gev$, as in Eq.~\eqref{eq:HPQCDnormalization}, and should not be added without accounting for its role in the rate fit. A precision prediction still requires QCD-improved matching and consistent $B\to K^*$ input with correlations.

The radiative generation of the $\eta_{2}$ portal can be seen directly from its renormalization-group equation. For the quartics chosen in Sec.~\ref{sec:model}, the leading term is
\begin{equation}
\frac{\dd\eta_2}{\dd\ln\mu_R}=\frac{4\lambda_3}{16\pi^2}\eta_1+\cdots .\label{eq:eta2beta}
\end{equation}
Starting with $\eta_2=0$, evolution over a factor of two in scale induces $|\delta\eta_2/\eta_1|\simeq4\lambda_3\ln2/(16\pi^2)=0.454\%$. This is comparable to the portal ratios for which the amplitude decomposition changes appreciably in Fig.~\ref{fig:eta}. The vanishing of $\eta_{12}$ is preserved by the corresponding logarithmic running in the mass-independent treatment used here, but the same is not true of $\eta_2$. The hierarchy is therefore radiatively sensitive, although this observation alone does not determine a model-independent ultraviolet fine-tuning measure.

\begin{figure}[t]
\centering\includegraphics[width=\columnwidth]{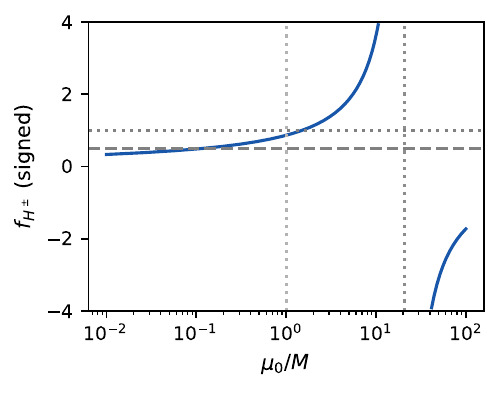}
\caption{Dependence of the signed charged-Higgs amplitude fraction $f_{H^\pm}$ on the boundary scale $\mu_0$ for BP2, with fixed heavy mass and $\tan\beta$. The horizontal gray lines correspond to $f_{H^\pm}=0.5$ and $1$, while the vertical gray lines indicate the reference boundary condition $\mu_0=M$ and the cancellation point $\mu_0/M\simeq21$, where the total amplitude coefficient vanishes. Values of $f_{H^\pm}>1$ indicate destructive interference between the mixing-induced and direct trilinear contributions.}\label{fig:signedboundary}
\end{figure}

The sign of the induced portal matters. Integrating the RGE in Eq.~\eqref{eq:eta2beta} from the boundary scale $\mu_0$, where $\eta_2(\mu_0)=0$, to the heavy-Higgs mass scale $M$, and neglecting the running of $\lambda_3$ and $\eta_1$ within the leading logarithm, we obtain
\begin{equation}
r(M)\equiv\frac{\eta_2(M)}{\eta_1(M)}
\simeq-\frac{4\lambda_3}{16\pi^2}\ln\frac{\mu_0}{M}.
\label{eq:signedboundary}
\end{equation}
Thus, for positive $\lambda_3$, imposing the boundary condition below (above) $M$ generates a positive (negative) portal ratio $r$ at $M$. For BP2, the positive $r$ branch corresponds to $\mu_0<M$; a higher boundary instead generates negative $r$. The positive-$r$ $75\%$ criterion corresponds approximately to $\mu_0/M\gtrsim0.64$ on that lower-scale branch. The opposite direction cannot be constrained by the same positive-$r$ threshold. Figure~\ref{fig:signedboundary} illustrates this using the exact tree-level normalization and the analytically evaluated central matching coefficients. At $\mu_0/M=0.1,1,2,10,100$ the leading-log $r$ values in percent are $+1.51,0,-0.454,-1.51,-3.02$; the respective signed shares are $0.48,0.86,1.125,3.62,-1.73$. At $2M$, the leading-log value $1.125$ differs slightly from the approximate $1.12$ obtained with the running-coupling boundary envelope of Fig.~\ref{fig:portal}; they use distinct approximations. A share above unity indicates cancellations, not a physical fraction of the rate. 

There is an important distinction between varying the renormalization scale $\mu_R$ in one model and varying the scale $\mu_0$ at which $\eta_2=0$ is imposed. The former must cancel order by order in a complete calculation; the latter changes the boundary condition and hence the physical parameter point. The dashed curves in Fig.~\ref{fig:portal} illustrate the second effect. It is also worth noting that enhanced two-loop amplitudes can occur in related CP-odd theories~\cite{Gao:2025}. The direct trilinear considered here already contributes without a large-$\tb$ suppression at one loop, while the leading logarithmic mixing effect is included above. The remaining finite two-loop terms have not been calculated.

We also examine the sensitivity of the light singlet mass to the heavy-scalar threshold. For this purpose we define
\begin{equation}
\Delta=\max_{\mu_R\in[M/2,2M]}
\frac{|\delta m_{ss}^2(\mu_R)|}{m_S^2}.\label{eq:Delta}
\end{equation}
The trilinear contribution is $\Delta_{\rm tri}=\mu_{22}^2\ln4/(8\pi^2m_S^2)$, which for $m_S=2.1\gev$ corresponds to $|\mu_{22}|\lesssim16\gev\sqrt{\Delta_{\rm tri}}$. The quartic contribution is $\delta m_{ss}^2|_{\kappa}=\kappa_{22}M^2(\ell_R-1)/(8\pi^2)$, so the quartic-alone criterion $|\delta m_{ss}^2|_{\kappa}=m_S^2$ depends on $\mu_R$. For $M=800\gev$ and $m_S=2.1\gev$, it gives $|\kappa_{22}|\simeq5.4\times10^{-4}$ at $\mu_R=M$, $1.4\times10^{-3}$ at $\mu_R=M/2$, and $2.3\times10^{-4}$ at $\mu_R=2M$. The benchmark choice $\kappa_1=\kappa_2=10^{-4}$ is below each of these single-term reference values. Including both contributions and their relative signs in Eq.~\eqref{eq:thresholds}, the scale-window diagnostic in Eq.~\eqref{eq:Delta} gives $\Delta=1.54$, $1.78$, and $3.36$ for BP1, BP2, and BP3, respectively.

A conditional mass target follows in the pure-$(s|H_2|^2)$ limit of Eq.~\eqref{eq:pureportal}. At fixed $\tb=20$ and target $|\Teff|$, $|\mu_{22}|=(3/4)|\Teff|m_W^2/(2v|g_0|)$. For positive $\kappa_{22}=10^{-4}$ the maximum in Eq.~\eqref{eq:Delta} is then
\begin{equation}
\Delta=\frac{\mu_{22}^2\ln4+\kappa_{22}M^2(1+\ln4)}{8\pi^2m_S^2}.
\end{equation}
Solving for $\Delta=3,5,10$ yields approximately $M=0.874,1.012,1.228\,\mathrm{TeV}$, respectively. These are illustrative threshold-budget targets in the pure-trilinear construction, not universal upper mass bounds, and do not follow from the original $\eta_1$-only boundary alone.

Finally, we check whether the electroweak vacuum is the global minimum of the tree-level potential. For the special quartics of Eq.~\eqref{eq:quartics}, the doublet dependence consists of a Hermitian quadratic form and a positive quartic depending only on $|\Phi_1|^2+|\Phi_2|^2$. At fixed $s$, the direction that minimizes the doublet quadratic form is its lowest-eigenvalue eigenvector. Minimizing also over the doublet norm reduces the problem to a one-dimensional, piecewise function of $s$. The stationary equation can then be converted to a polynomial of degree eight, with the original branch conditions used to reject spurious roots introduced by squaring.

For the four displayed central portals and the rate-refitted $r=1\%$ deformation of BP2, exact-rational root isolation and branch sign tests establish the electroweak vacuum as the unique tree-level minimum. The doublet quadratic matrix is nondegenerate at the relevant stationary points, excluding additional charge- or CP-breaking extrema in this specialized potential. The reproducible certificate uses exact decimal rational inputs for the displayed couplings, masses and $v=246.22\gev$, with all dependent potential coefficients reconstructed algebraically. A separate CP-even one-loop multistart calculation finds no lower minimum among the starts examined; the relative depth shifts are approximately $1.1\%$ for BP2/BP1 and $1.0\%$ for BP3. This numerical Landau-gauge test does not extend the exact tree-level classification to a gauge-independent global one-loop proof. The reduction and verification strategy are detailed in Appendix~\ref{app:vacuum}.

\section{Invisible decays and early-Universe depletion}\label{sec:invisible}
The light scalar must decay predominantly into particles that are not detected. A simple possibility is a Dirac fermion $\chi$ coupled to the singlet through
\begin{equation}
\mathcal L_\chi=\bar\chi(i\slashed\partial-m_{\chi0})\chi-y_\chi s\bar\chi\chi.\label{eq:darklag}
\end{equation}
With $\langle s\rangle=0$ and before introducing the small neutrino mixing below, we have $m_\chi=m_{\chi0}$. For $m_S>2m_\chi$, the decay width is
\begin{equation}
\Gamma(S\to\chi\bar\chi)=\frac{y_\chi^2a_3^2m_S}{8\pi}
\left(1-\frac{4m_\chi^2}{m_S^2}\right)^{3/2}.\label{eq:widthS}
\end{equation}
where $a_3\simeq1$ in our benchmarks. Taking $y_\chi=0.1$, $m_\chi=0.3\gev$, and $m_S=2.1\gev$, we obtain $\Gamma(S\to\chi\bar\chi)\simeq7.35\times10^{-4}\gev$, which is much larger than the mixing-suppressed visible widths. Therefore it is the daughter fermions, rather than the parent scalar, that must provide the missing-energy signature.

If $\chi$ subsequently decays visibly, its survival probability over a distance $L_{\rm det}$ is $\exp[-L_{\rm det}/(\beta\gamma c\tau_\chi)]$. Since the two daughters have correlated boosts and opposite directions in the scalar rest frame, the event probability requires an angular average of their combined survival factors. Evaluating the joint angular average in Eq.~\eqref{eq:escapeexplicit} for an illustrative $L_{\rm det}=3\,\mathrm m$, we find geometric escape probabilities of $0.604$ and $0.950$ for $\tau_\chi=10^{-8}$ and $10^{-7}\,\mathrm s$, respectively. These values describe simplified decay kinematics, not Belle II selection efficiencies. If the final daughter particles are themselves invisible, their decay need not alter the missing-energy signature.

The stable-$\chi$ realization has a separate cosmological difficulty: for $m_\chi<m_S/2$, annihilation to two on-shell $S$ states is closed, and annihilation through a virtual $S$ into the SM is suppressed by the small visible couplings. Related scalar portals can substantially overproduce thermal relics~\cite{McKeen:2023}. Decay into lighter but stable dark particles is not by itself a depletion mechanism. We instead consider the following minimal extension, in which the missing energy is not identified with stable dark matter.

\subsection{A lepton-number-preserving neutrino portal}\label{sec:nuportal}
We take the fermion in Eq.~\eqref{eq:darklag} to be a Dirac heavy neutral lepton (HNL) and add
\begin{equation}
\Delta\mathcal L=-y_N\overline{L_\tau}\widetilde\Phi_2\chi_R+\hcs .\label{eq:nuportal}
\end{equation}
Here $\widetilde\Phi_2=i\sigma_2\Phi_2^*$; no additional light states are introduced. The independent dark fermion number is replaced by total lepton number, $L(\chi_{L,R})=1$, $L(s)=L(\Phi_i)=0$. In the convention $\Phi_2$ odd and $L_\tau$ even under the doublet $\Ztwo$, both $\chi$ chiralities can be chosen odd; Eq.~\eqref{eq:nuportal}, the Dirac mass and the singlet Yukawa are then invariant. We neglect the ordinary neutrino masses in the kinematics and assume that their origin is independent of this interaction. With $m_D=y_Nv_2/\sqrt2$, the heavy mass and active mixing are
\begin{equation}
 m_\chi=\sqrt{m_{\chi0}^2+m_D^2},\qquad
 u\equiv |U_{\tau\chi}|^2=\frac{m_D^2}{m_\chi^2}.
 \label{eq:numixing}
\end{equation}
There is one massless left-handed combination in this approximation; no Majorana mass is generated by the Dirac mixing alone. We assume tau-flavor dominance. For $m_\chi=0.30\gev$ and $u=3\times10^{-6}$, Eq.~\eqref{eq:numixing} gives $y_N=2.99\times10^{-6}$ at $\tb=20$. We adjust $m_{\chi0}$ to keep the heavy mass fixed. The diagonal $S\bar\chi\chi$ Yukawa is changed only at relative order $u$, and the off-diagonal $S\bar\nu\chi$ coupling is of order $y_\chi\sqrt u$. Its additional two-body scalar width is suppressed by $u$; it does not remove the dominant missing-energy channel. The added doublet Yukawa is too small to appreciably modify the quoted scalar matching or collider widths at their accuracy.

\subsection{Lifetime and detector escape}
The HNL decays through its weak neutral current. For pure tau mixing, charged-current final states containing an on-shell tau are closed at $0.30\gev$. The single-pion and three-neutrino partial widths in the Dirac convention are~\cite{Bondarenko:2018}
\begin{align}
\Gamma_{\nu\pi^0}&=\frac{G_F^2 f_\pi^2 m_\chi^3u}{32\pi}
 \left(1-\frac{m_{\pi^0}^2}{m_\chi^2}\right)^2,\label{eq:hnlpi}\\
\Gamma_{3\nu}&=\frac{G_F^2m_\chi^5u}{192\pi^3}.
\end{align}
The charged-lepton neutral-current widths, including their masses, are specified in Appendix~\ref{app:cosmo}. Table~\ref{tab:hnl} summarizes the calculation. The four-mode lifetime estimate is $4.80\times10^{-4}\,\mathrm{s}$, with the single-pion channel alone giving the upper estimate $5.57\times10^{-4}\,\mathrm{s}$ at leading order. Near-threshold multipion, radiative, and off-shell scalar contributions have not been included in the four-mode sum. They must be included for a precision HNL recast; the dominant pion channel already establishes a short cosmological lifetime.

\begin{table}[t]
\caption{Illustrative Dirac HNL completion at $m_\chi=0.30\gev$, $u=3\times10^{-6}$. The listed widths are per particle (the antiparticle has the same width). The four-mode result is not a full hadronic width.}\label{tab:hnl}
\begin{ruledtabular}
\begin{tabular}{lc}
Channel or quantity & Value\\ \hline
$\Gamma_{\nu\pi^0}$ [GeV] & $1.182\times10^{-21}$\\
$\Gamma_{3\nu}$ [GeV] & $1.666\times10^{-22}$\\
$\Gamma_{\nu e^+e^-}$ [GeV] & $2.094\times10^{-23}$\\
$\Gamma_{\nu\mu^+\mu^-}$ [GeV] & $1.230\times10^{-24}$\\
$\Gamma_{\rm four}$ [GeV] & $1.371\times10^{-21}$\\
$\tau_{\rm four}$ [s] & $4.80\times10^{-4}$\\
$P_{\rm esc}$ ($L_{\rm det}=3$ m, four modes) & $0.9999893$\\
\end{tabular}
\end{ruledtabular}
\end{table}

We evaluate Eq.~\eqref{eq:escapeexplicit} with the relative azimuth retained in the successive boosts. Requiring both HNLs to escape, including those that would decay only into neutrinos, is conservative for a geometric estimate. At the four-mode lifetime $P_{\rm esc}=0.9999893$; even doubling the total width as a sensitivity test gives $0.9999786$. Thus the benchmark production normalization is effectively unchanged by escape in this approximation. The result does not incorporate the actual detector response or HNL scattering, whose weak cross sections are mixing suppressed.

Existing tau-mixing searches include the CHARM reinterpretation, BaBar and Belle~\cite{Boiarska:2021,BaBar:2023HNL,Belle:2024HNL}. BaBar's tabulated 95\% CL upper limit at $300\,\mathrm{MeV}$ is $9.67\times10^{-3}$ with systematic uncertainties. The candidate is below this limit by more than three orders of magnitude. A graphical comparison with the low-mass end of the CHARM and Belle curves (Fig.~2 of Ref.~\cite{Belle:2024HNL}) is also encouraging, but does not provide a numerical limit at the exact benchmark. These searches assume standard HNL production and decay. Scalar-mediated production (including rare $B$ decays) and changes in the visible branching fractions would require an independent recast, and no combined exclusion contour is claimed here.

\subsection{Early-Universe depletion}\label{sec:cosmodepletion}
The neutrino portal removes the exact symmetry stabilizing the original massive dark relic; the final energy is returned to SM particles. This distinction matters: simply accelerating an HNL decay into stable dark radiation or matter can strengthen rather than weaken cosmological constraints~\cite{HNLdarkBBN:2026}. For thermally produced HNLs above the pion threshold, detailed nucleosynthesis calculations give a characteristic lifetime requirement near $0.02\,\mathrm{s}$~\cite{Boyarsky:2021BBN}. Our lifetime is substantially shorter. To check that this comparison is not solely a lifetime argument, we perform a simplified abundance evolution including inverse decays. We assume a homogeneous, initially thermalized SM bath and negligible lepton asymmetry. At $T\leq100\,\mathrm{MeV}$ the $2.1\gev$ scalar is Boltzmann suppressed; we take no late nonthermal source of either heavy state.

\begin{figure}[t]
\centering
\includegraphics[width=.93\columnwidth]{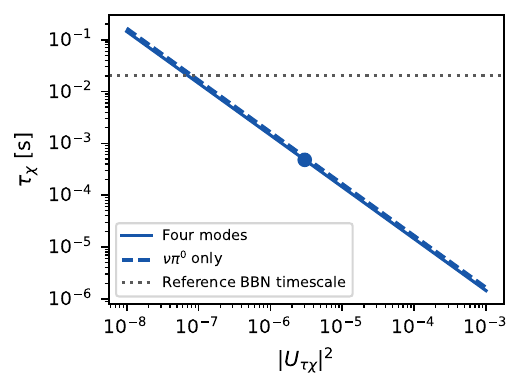}\\[-1mm]
\includegraphics[width=.93\columnwidth]{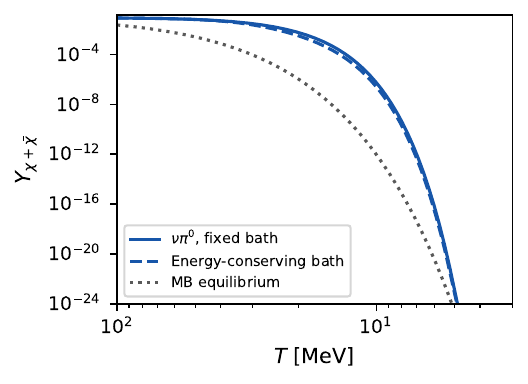}
\caption{Top: Dirac HNL lifetime at fixed $m_\chi=0.30\gev$ from the four-mode estimate and the pion-only upper estimate. The horizontal line denotes the representative BBN lifetime scale of Ref.~\cite{Boyarsky:2021BBN}, not an exact exclusion contour for this model. Bottom: illustrative decay/inverse-decay evolution with the pion width and an intentionally large initial abundance, with and without energy-density feedback; the equilibrium curve is shown for reference.}\label{fig:hnlcosmo}
\end{figure}

Figure~\ref{fig:hnlcosmo} shows the lifetime and abundance diagnostics. We deliberately retain only the pion partial width in the depletion stress test and initialize at $T=100\,\mathrm{MeV}$ with a large yield $Y_{\chi+\bar\chi}=0.08595$, corresponding to the relativistic Maxwell--Boltzmann value at $g_{*s}=10.75$. We also evolve from the equilibrium abundance at the initial temperature. The fixed-radiation-background calculation gives $Y=5.28\times10^{-7}$ at $10\,\mathrm{MeV}$, and $\rho_\chi/\rho_{\rm rad}=2.22\times10^{-5}$. Since the large initial HNL population can temporarily contribute significantly to the expansion rate, we also solve an energy-conserving, single-temperature bath system including its energy density in $H$. This gives $Y=2.41\times10^{-7}$ and $\rho_\chi/\rho_{\rm rad}=1.01\times10^{-5}$ at $10\,\mathrm{MeV}$. In both simplified treatments the abundance becomes negligible by $5\,\mathrm{MeV}$ (below $10^{-18}$ in yield). The equations and assumptions are given in Appendix~\ref{app:cosmo}. These results indicate efficient early depletion even for the deliberately large initial population. For comparison, active-neutrino decoupling takes place around the MeV scale~\cite{Froustey:2020}. No new stable massive or relativistic dark species remains in this completion.

To estimate the sensitivity to the bath equation of state, we repeat the energy-conserving evolution with ideal-gas massive muons and charged and neutral pions added to the photons, electrons and neutrinos. At $100\,\mathrm{MeV}$ this gives $g_\rho=16.37$ and $g_{*s}=16.17$, decreasing to $10.76$ at $10\,\mathrm{MeV}$. For the same initial yield as above we obtain $Y(10\,\mathrm{MeV})=2.23\times10^{-7}$ and $\rho_N/\rho_b=9.38\times10^{-6}$; for the same initial number density the results are $1.83\times10^{-7}$ and $7.70\times10^{-6}$. All three energy-conserving treatments give $Y<10^{-18}$ at $5\,\mathrm{MeV}$. This modest equation-of-state change does not remove the limitations of the common-temperature treatment.

The model therefore has a renormalizable route to eliminating the stable-relic problem while maintaining the missing-energy signature. The early-depletion and laboratory comparisons are screening calculations, rather than a full cosmological or experimental validation. In particular, the thermal history near the QCD crossover, weak and scalar-mediated scattering, nonthermal HNL spectra, separate electromagnetic and neutrino energy transfer, meson-induced neutron--proton conversion and the nuclear reaction network are not solved here. A quantitative prediction for $N_{\rm eff}$, D/H and $Y_p$ would require those calculations. We do not identify $\chi$ as dark matter and assume that the observed dark matter is supplied independently. Nor does this completion resolve the separate vetoed-pole and heavy-Higgs search issues in Sec.~\ref{sec:tests}.

\section{Experimental constraints}\label{sec:tests}
\subsection{The Belle invisible-particle search}
The Belle Collaboration has performed a dedicated search for invisible particles in rare $B$ decays using $711\,\mathrm{fb}^{-1}$ of data~\cite{Belle:2026FIP}. For the channel $B^+\to K^+X_{\rm inv}$, the analysis removes several mass regions affected by peaking SM backgrounds. For narrow peaking backgrounds the analysis removes events within three peak resolutions of the background peak. The vetoed intervals quoted are~\cite{Belle:2026FIP}
\begin{equation}
(1.74,2.11),\quad(2.93,3.15),\quad(3.48,3.55)\gev .\label{eq:Belleveto}
\end{equation}
The central benchmark $m_S=2.10\gev$ lies in the first of these intervals. This means that the search does not provide a published on-shell upper limit for our benchmark. Belle also states that the two-body interpretation of the Belle II excess is excluded at the tested masses below $1.74\gev$, between $2.11$ and $2.93\gev$, between $3.15$ and $3.48\gev$, and between $3.55$ and $4.70\gev$~\cite{Belle:2026FIP}. In particular, the preferred range around $2.1\gev$ contains a vetoed part and a neighboring region in which the target two-body explanation is excluded under Belle's signal assumptions. We distinguish these published exclusions from the assessment of sensitivity at the veto boundary.

\begin{figure}[t]\centering
\includegraphics[width=\columnwidth]{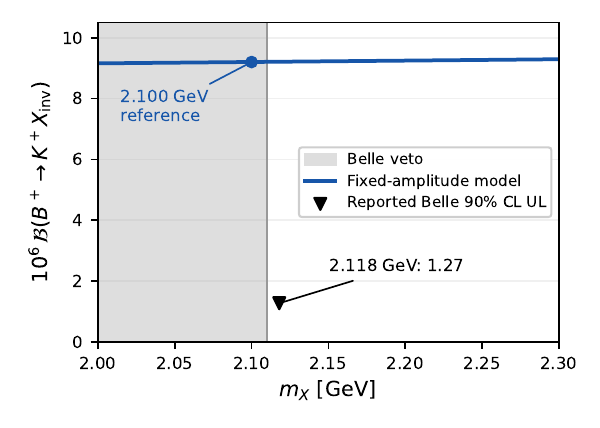}
\caption{Mass continuation of the $B^+\to K^+S$ rate at fixed $\Teff$ and $P_{\rm inv}=1$, using the lattice form factor and phase space (blue). The gray region marks the first Belle background veto. The filled blue point denotes the Belle II reference normalization; the black downward marker is the reported Belle observed $90\%$ CL upper limit at the tested $2.118\gev$ hypothesis, identified in HEPData Table~3 by Ref.~\cite{Belle:Table3,Marcantonio:2026pc}. No upper limit is drawn inside the veto.}\label{fig:BelleMass}
\end{figure}

\begin{figure}[t]\centering
\includegraphics[width=\columnwidth]{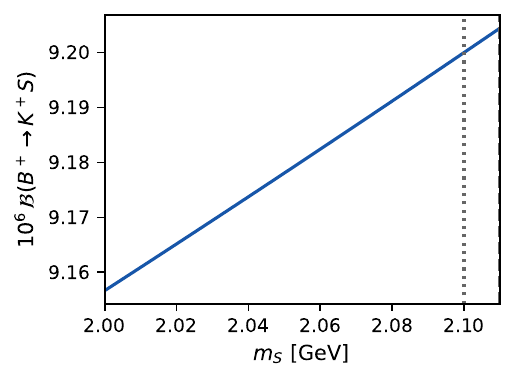}
\caption{BP2 central-input continuation across the overlap of the preferred mass range and the first Belle veto. The upper edge is not an interior veto point.}\label{fig:vetooverlap}
\end{figure}

Before comparing with the limits, it is useful to examine how the model rate changes when the scalar mass is varied. Keeping the short-distance coefficient fixed at its $m_0=2.1\gev$ value, Eq.~\eqref{eq:rateK} gives
\begin{equation}
\begin{split}
\frac{\BR_{K S}(m)}{\BR_{K S}(m_0)}={}&\frac{f_0^2(m^2)}{f_0^2(m_0^2)}\\
&\times\frac{\lambda_K^{1/2}(m_{B^+}^2,m_{K^+}^2,m^2)}{\lambda_K^{1/2}(m_{B^+}^2,m_{K^+}^2,m_0^2)},
\end{split}\label{eq:masscontinuation}
\end{equation}
The resulting branching fractions are $9.209\times10^{-6}$, $9.245\times10^{-6}$, and $9.293\times10^{-6}$ at $m_S=2.12$, $2.20$, and $2.30\gev$, respectively, compared with $9.200\times10^{-6}$ at the reference mass. Thus the rate changes by only about $1.0\%$ between $2.1$ and $2.3\gev$. Figure~\ref{fig:BelleMass} shows this smooth mass dependence together with the veto and the mass ranges quoted by Belle. The result is a continuation of the production rate at fixed amplitude, rather than a new scalar-potential fit or detector-level likelihood calculation.
Within the external preferred mass interval, the overlap with the first Belle veto is approximately $2.00\le m_S<2.11\gev$. A central-input continuation across this overlap gives $\BR=9.157$--$9.204\times10^{-6}$ at fixed $\Teff$ (upper endpoint shown only for orientation). Refitting the rate at each mass with the analytic BP2 matching coefficients gives $\eta_1$ from $-18.427$ to $-18.379\gev$, with the diagonal singlet mass adjusted by Eq.~\eqref{eq:mss}. Figure~\ref{fig:vetooverlap} displays the fixed-amplitude rate continuation; the portal refit is recorded in the accompanying data. This is an approximate refit, not a new vacuum, collider, or detector-acceptance scan. In particular, the $D^{(*)0}$ background veto weakens the direct experimental test in the overlap; it does not provide positive evidence for the new pole.

The numerical series for the fully invisible $B^+\to K^+X$ signal is available in HEPData Table~3~\cite{Belle:Table3}. The closest tested mass was identified as $2.118\gev$~\cite{Marcantonio:2026pc}, with an observed $90\%$ CL upper limit of $1.27\times10^{-6}$; the $2.092\gev$ grid point is vetoed and has no reported limit. At $2.118\gev$, Eq.~\eqref{eq:masscontinuation} gives $9.208\times10^{-6}$ for the continued central rate, a factor $7.25$ above that limit. For orientation, the central and lower-end Belle II reference rates at $2.10\gev$ are factors $7.24$ and $4.57$ above the nearby limit, respectively. These last ratios compare different masses and are not a confidence-level test at $2.10\gev$.

The veto edge cannot be treated as a sharp acceptance boundary for a new signal. Belle fits the reconstructed hadron momentum with two Gaussians sharing a mean~\cite{Belle:2026FIP}. A $10\,\mathrm{MeV}$ mass shift near $2.10\gev$ changes the kaon momentum by only $4.09\,\mathrm{MeV}/c$. The relevant mass resolution is approximately $50\,\mathrm{MeV}/c^2$ near our benchmark~\cite{Marcantonio:2026pc}; the separation of the reference and tested hypotheses is thus only $0.36$ of that resolution. The mass-offset signal-injection study in Fig.~5.7 of Ref.~\cite{Marcantonio:thesis} indicates a small reduction in mean significance for offsets up to half the resolution. This supports sensitivity to a nearby narrow signal, but does not by itself determine an upper limit or its coverage at the veto boundary. The veto addresses $B^+\to K^+D^{(*)0}$ backgrounds with neutral-charm decays containing $K_L$ mesons, whose detection efficiency is uncertain~\cite{Marcantonio:2026pc}. A mass-specific signal and background treatment is needed to quantify the constraint on the $2.10\gev$ pole.

Under the common narrow-invisible signal assumptions, the factor-of-seven discrepancy is a tension between the Belle search and the two-body interpretation of the Belle II data, not a feature peculiar to the charged-Higgs portal. It does not establish that either measurement is incorrect, nor does it exclude a general three-body interpretation of the missing-energy excess. We therefore keep the reference benchmark to study the production mechanism, without claiming that the veto ensures its viability or that the nearby limit formally excludes it. Resolving the tension requires an experimental investigation of the vetoed region.

For the original Belle II interpretation, the template of Ref.~\cite{Gartner:2026} with $\Gamma_X=0.1\gev$ represents the experimentally unresolved narrow-width regime. Our scalar width, $\Gamma_S\simeq7.35\times10^{-4}\gev$, is much smaller. It is therefore appropriate to use the published narrow-resonance mass and rate as the reference input, provided the fully invisible topology is assumed. This use of a published fit should not be confused with a new significance or Bayesian model comparison obtained for our particular ultraviolet theory.

A model-specific Belle II likelihood analysis would require the publicly released event reweighting and detector-response information~\cite{BelleII:2025lik}, with the true $q^2$ spectrum propagated to the reconstructed distribution. The importance of these assumptions has been emphasized in recent reinterpretations of light-axion signals~\cite{Abumusabh:2026}. We do not perform such a fit or a statistical combination of the Belle and Belle II measurements here.

\subsection{Heavy-Higgs searches}\label{sec:collider}
The same heavy doublet responsible for $b\to sS$ is constrained by LHC searches for bottom-associated $H/A\to b\bar b$ and charged $H^\pm\to tb$~\cite{Li:2024,ATLAS:2021tb,CMS:SUS24001}. Type Y has the same heavy-Higgs quark Yukawa factors as Type II, but differs in its charged-lepton couplings. Type-II $\tau\tau$ limits therefore cannot be transferred without recalculating the branching fractions~\cite{ATLAS:2020zms}. We evaluate absolute rates for the two directly applicable channels, keeping their production conventions separate.

\paragraph{Production and decay inputs.}
We calculate the aligned doublet-sector widths with 2HDMC~1.8.0~\cite{Eriksson:2009} with its QCD corrections enabled, and neutral production with SusHi~1.7.0~\cite{Harlander:2012,Harlander:2016}. The model inputs are $m_h=125.25\gev$, $m_H=m_A=m_{H^\pm}=M$, $\sin(\beta-\alpha)=1$, $\lambda_6=\lambda_7=0$, and $m_{12}^2=M^2\tb/(1+\tb^2)$. The flipped Yukawa assignment is checked explicitly against the program's quark and lepton couplings. The SM inputs include $G_F=1.1663787\times10^{-5}\gev^{-2}$, $m_t^{\rm pole}=172.5\gev$, $\overline m_b(\overline m_b)=4.18\gev$, and $\alpha_s(m_Z)=0.118$. The decay calculation evolves the quark masses and includes the QCD corrections implemented by 2HDMC; it does not use the fixed-mass leading-order estimates in Appendix~\ref{app:auxiliary}.

The neutral production runs use LHAPDF~6.5.6~\cite{Buckley:2014} and the order-appropriate MMHT2014 parton distributions~\cite{HarlandLang:2014}. At $\sqrt s=13\,\mathrm{TeV}$, we evaluate $b\bar b\to H,A$ inclusively at NNLO in the five-flavor scheme (5FS), with central scales $(\mu_R,\mu_F)=(M,M/4)$. Separate $H$ and $A$ executions give equal bottom-associated cross sections at the same $M$ and $\tb$, as expected for the massless-bottom 5FS with equal Yukawa magnitudes~\cite{Harlander:2016}. Gluon fusion is evaluated separately, retaining exact top- and bottom-mass dependence through NLO and the default NNLO heavy-top correction, with $(\mu_R,\mu_F)=(M/2,M/2)$. It is not added to the bottom-associated signal tested by CMS. The 5FS rates are retained as numerical reference predictions, with their input conventions specified above; the independent matched-reference rescaling below provides a second rate estimate. The original generator cards, logs, source-installation recipes and numerical outputs accompany the research archive; the rate assembly and independent width check are reproducible from the archived outputs without reinstalling the external generators.

The singlet modes are added to the ordinary 2HDMC widths using the full tree-level scalar eigenvectors and cubic couplings. These include $H\to hS,SS,hh,\chi\bar\chi$, $A\to ZS,Zh$, and $H^\pm\to W^\pm S,W^\pm h$; the tiny induced $H\to WW,ZZ$ widths are also retained. For the selected points, the largest fractional change of an ordinary heavy-$H$ Yukawa coupling is below $3\times10^{-7}$, its mass shift is below $0.08\,\mathrm{MeV}$, and the extra widths change the total widths by less than $1.3\times10^{-5}$. We therefore use aligned-doublet ordinary widths with these additional tree-level modes, rather than attributing a singlet implementation to 2HDMC. All heavy widths satisfy $\Gamma/M<0.006$.

\paragraph{Neutral-Higgs rate comparison.}
The CMS search~\cite{CMS:SUS24001} constrains a narrow resonance produced in association with bottom quarks. For the degenerate, CP-conserving $H,A$ pair, we compare the sum
\begin{equation}
\begin{split}
\Sigma_{bb}(M)={}&\sigma_{bbH}(M)\BR(H\to b\bar b)\\
&+\sigma_{bbA}(M)\BR(A\to b\bar b)
\end{split}\label{eq:cmsformula}
\end{equation}
with the common-mass limit. This is the narrow-state, compatible-acceptance approximation underlying the near-aligned Type-Y interpretation: the scalar and pseudoscalar contributions are added incoherently in the unpolarized, CP-conserving approximation. Their splitting is negligible compared with the experimental mass resolution. We do not simulate the relative acceptance or reconstruct the CMS likelihood.

Table~\ref{tab:neutralV24} gives the explicit predictions. BP4 is an additional interpolation in the model parameters, with $M=900\gev$, $\tb=20$, and $\eta_1=-22.1124\gev$, refitted to the same light-scalar rate; its signed charged-Higgs amplitude share is $0.8351$. The CMS observed limits at the exact heavy-mass nodes are extracted from the vector paths and markers of the official Fig.~14 PDF. A separate $2\%$ extraction envelope covers the plotted-line calibration; it is not an experimental uncertainty. The values are graphical estimates from the published vector figure rather than the tabulated experimental likelihood or HEPData numbers.
\begin{table*}[t]
\caption{Neutral-Higgs rates at $13\,\mathrm{TeV}$ using actual SusHi 5FS NNLO production and QCD-corrected 2HDMC decays supplemented by the singlet modes. $U_{95}^{\rm CMS}$ is the vector-derived observed limit from Fig.~14 of Ref.~\cite{CMS:SUS24001}, with a separate $2\%$ extraction envelope. $R_{bb}=\Sigma_{bb}/U_{95}^{\rm CMS}$ is an inclusive-rate comparison under the stated signal assumptions, not a new likelihood exclusion. Rates are in pb.}\label{tab:neutralV24}
\begin{ruledtabular}\begin{tabular}{lrrrrrrr}
Point & $M$ [GeV] & $\tb$ & $\BR(H\to bb)$ & $\BR(A\to bb)$ & $\Sigma_{bb}$ & $U_{95}^{\rm CMS}$ & $R_{bb}$\\
BP1 & 800 & 15 & 0.942 & 0.933 & 0.1240 & 0.207 & 0.599 \\
BP2 & 800 & 20 & 0.981 & 0.977 & 0.2303 & 0.207 & 1.112 \\
BP3 & 1000 & 20 & 0.979 & 0.977 & 0.0712 & 0.278 & 0.256 \\
BP4 & 900 & 20 & 0.980 & 0.977 & 0.1251 & 0.230 & 0.544 \\
\end{tabular}\end{ruledtabular}
\end{table*}

The central prediction for BP2 exceeds the plotted limit by about $11\%$, whereas BP1, BP3, and BP4 have ratios $0.599$, $0.256$, and $0.544$. Thus BP2 is under neutral-Higgs pressure and is retained as a mechanism and portal-sensitivity example, rather than presented as a collider-safe benchmark. BP1 and BP3 demonstrate that the original family retains charged-Higgs amplitude shares of $78.2\%$ and $80.4\%$ at smaller values of this rate ratio. The singlet cascade widths are much too small to change these conclusions appreciably.

The seven correlated scale choices vary $(\mu_R,\mu_F)$ by factors $(1,1)$, $(1/2,1/2)$, $(1/2,1)$, $(1,1/2)$, $(1,2)$, $(2,1)$, and $(2,2)$ around the central pair. They change $\Sigma_{bb}$ by approximately $-1.2\%$ to $+1.8\%$ at $800\gev$, and $-0.9\%$ to $+1.5\%$ at $1\,\mathrm{TeV}$. We also evaluate all 25 MMHT2014 $68\%$-CL Hessian eigenvector pairs and the fitted-PDF variation $\alpha_s(m_Z)=0.118\pm0.001$~\cite{HarlandLang:2015alpha}. Combining the upward and downward PDF and $\alpha_s$ components separately in quadrature gives $+4.93/-5.92\%$, $+5.52/-6.61\%$, and $+6.14/-7.31\%$ at $M=800$, $900$, and $1000\gev$, respectively. These uncertainties are correlated between $H$ and $A$ in the present 5FS calculation. The scale and PDF+$\alpha_s$ components are kept separate and are not a complete theory error: finite-bottom-mass effects, four-/five-flavor matching, bottom-Yukawa input variation, branching-fraction uncertainties, and signal acceptance remain distinct. In particular, the current working-group recommendation uses matched calculations~\cite{Bonvini:2015,Bonvini:2016,HXSWG:bbH}; our direct 5FS result is not such a prediction. A downward shift of about $10\%$ in BP2's total signal rate would bring its central ratio to unity. We consequently report its central-rate exceedance without claiming a robust new $95\%$-CL exclusion or importing the narrow scale band as the full uncertainty.

As a separate matched-production cross-check, we use the LHC Higgs Cross Section Working Group YR4 $13$-TeV Santander-matched scalar bottom-associated reference grid~\cite{HXSWG:bbH,HXSWG:YR4}. At $M=800,900,1000\gev$ the unit-bottom-Yukawa scalar cross sections are $2.692\times10^{-4}$, $1.457\times10^{-4}$ and $8.258\times10^{-5}$ pb. Rescaling by $\tb^2$ and adding the quoted $H,A$ branching fractions yields the proxy in Table~\ref{tab:matchedproxy}. Using the scalar grid also for the pseudoscalar is an approximation: equality holds in the massless-bottom 5FS but need not hold for finite-mass 4FS terms. The official CMS journal Fig.~14 supplies the vector-derived limits used here; the corresponding public HEPData record is cited in Ref.~\cite{CMS:HEPData}. We use the figure-derived estimates in this comparison. In the official flipped-model interpretation, Fig.~20(c) at $900\gev$ indicates an alignment limit of roughly $\tb\sim28$ (graphical reading), consistent with BP4 at $\tb=20$ being below the central curve.
\begin{table}[t]
\caption{Matched scalar-reference proxy for the combined bottom-associated $H,A$ signal at 13 TeV. $U_{95}$ is the inherited CMS figure-derived limit; the interval varies only the reference grid production uncertainty, correlated between $H,A$. All cross sections are in pb.}\label{tab:matchedproxy}
\begin{ruledtabular}\begin{tabular}{lrrr}
Point & $\Sigma_{bb}^{\rm proxy}$ & $U_{95}$ & $\Sigma_{bb}^{\rm proxy}/U_{95}$\\
\midrule
BP1 & 0.11357 & 0.207 & 0.549 [0.465,0.641]\\
BP2 & 0.21084 & 0.207 & 1.019 [0.863,1.190]\\
BP3 & 0.06461 & 0.278 & 0.232 [0.194,0.275]\\
BP4 & 0.11405 & 0.230 & 0.496 [0.417,0.584]\\
\end{tabular}\end{ruledtabular}
\end{table}
BP2 remains marginally above the observed central curve with this proxy but the reference uncertainty straddles unity. It is neither established as excluded nor established as allowed. BP1 and BP3 are the more robust targets within the rate comparisons considered.

\paragraph{Charged Higgs bosons.}
For $pp\to tbH^\pm$ we use the official $13$-TeV heavy-charged-Higgs grid~\cite{HXSWG:YR4,HXSWG:charged,Flechl:2014}, which provides Santander-matched NLO Type-II predictions without supersymmetric QCD corrections. Its exact $M,\tb$ rows apply to Type-Y quark couplings at this production accuracy~\cite{Flechl:2014}. The YR4 table is for one charge, while the ATLAS search includes its charge conjugate~\cite{ATLAS:2021tb}. Accordingly,
\begin{equation}
\Sigma_{tb}=2\,\sigma_{tH^-}^{\rm grid}\,\BR(H^+\to t\bar b),\qquad
R_{tb}=\frac{\Sigma_{tb}}{U_{95}^{\rm ATLAS}}.\label{eq:chargedrate}
\end{equation}
Both the central production cross section and its absolute uncertainty columns are multiplied by two; the branching fraction is not. We use the Type-Y branching fractions including the small singlet cascades. The ATLAS observed limits at the exact mass nodes are taken from the HiggsBounds data maintainers' transcription of the official HEPData table, checked against the original Fig.~6.
\begin{table}[t]
\caption{Both-charge $tbH^\pm$ production times the model branching fraction, compared with the ATLAS $95\%$-CL observed limits~\cite{ATLAS:2021tb}. Cross sections and limits are in pb. The production grid and experimental mass nodes are used without interpolation.}\label{tab:chargedV24}
\begin{ruledtabular}\begin{tabular}{lrrrr}
Point & $\BR(H^+\to tb)$ & $\Sigma_{tb}$ & $U_{95}^{\rm ATLAS}$ & $R_{tb}$\\
BP1 & 0.9978 & 0.00698 & 0.12854 & 0.054 \\
BP2 & 0.9978 & 0.01181 & 0.12854 & 0.092 \\
BP3 & 0.9978 & 0.00429 & 0.04592 & 0.093 \\
BP4 & 0.9978 & 0.00703 & 0.06904 & 0.102 \\
\end{tabular}\end{ruledtabular}
\end{table}
The ratios in Table~\ref{tab:chargedV24} are $0.054$--$0.102$. Even using the upper production uncertainty supplied in the grid, all remain below $0.13$. Thus this charged-Higgs search does not exclude the selected points within the stated production and narrow-width assumptions.

The CMS $H^\pm\to tb$ search of Ref.~\cite{CMS:B2G24008} covers $200$--$1000\gev$ and constrains charged-Higgs production in a generalized 2HDM with additional flavor-dependent Yukawa couplings, notably $\rho_{tc}$ (and, in the published analysis, $\rho_{tu}$ and $\rho_{tt}$). Its single-$H^\pm$ production topology and semileptonic top-decay acceptance are not those of the Type-Y $tbH^\pm$ signal with only natural-flavor-conserving couplings. We therefore use the ATLAS $tbH^\pm$ rate comparison without combining the two searches.

\subsection{Other flavor and Higgs constraints}
We select $M_{H^\pm}\ge800\gev$ as a conservative benchmark cut for radiative $B$ decays. Earlier Type-II analyses motivated limits in the approximate $570$--$800\gev$ range~\cite{Misiak:2017bgg,Misiak:2020}. The updated calculation of Misiak \emph{et al.} gives $M_{H^\pm}>670\gev$ at $95\%$ CL for any $\tb$ in Type II~\cite{Misiak:2026}. Since Type Y shares the charged-Higgs quark couplings, the same leading charged-Higgs restriction is applicable here. Thus BP2 and BP1 lie $130\gev$ above that published mass threshold, and BP3 lies $330\gev$ above it; $800\gev$ is our chosen cut, not the current exclusion boundary.

For BP2 we also obtain the illustrative estimates $\BR(\Upsilon(3S)\to\gamma S)\simeq5.2\times10^{-9}$, $\BR(B^+\to K^+S)\BR(S\to\mu^+\mu^-)\simeq9\times10^{-17}$, and $\BR(h\to\mathrm{inv})\simeq1.75\times10^{-5}$, to be compared with the corresponding searches~\cite{BaBar:2008aby,LHCb:2016awg,ATLAS:2023tkt}. For the radiative $\Upsilon(3S)$ estimate we use a low-scale, pole-like bottom-mass input $m_b^\Upsilon=4.8\gev$ and an illustrative fixed correction $F_{\rm QCD}=0.5$. The invisible-Higgs estimate uses the full tree-level mass-eigenstate $hSS$ trilinear of the specified potential, including mixing-induced cubic terms, instead of identifying the coupling with $\kappa_{11}v$ alone. The formulas, numerical input conventions, and limitations of these auxiliary estimates are collected in Appendix~\ref{app:auxiliary}. With the lattice $B\to K$ and legacy $B\to K^*$ inputs, the illustrative $B^0\to K^{*0}S$ rate is approximately $9.6\times10^{-6}$. The published Belle limit assumes an SM-like missing-energy spectrum~\cite{Grygier:2017tzo} and therefore cannot be directly applied to our two-body signal.

\paragraph{Concrete experimental targets.} AThe results of Table~\ref{tab:matchedproxy} indicate that improving the sensitivity of the CMS search for bottom-associated $H/A$ production by factors of approximately $1.8$ and $4.3$ would allow it to probe the central predictions of BP1 and BP3, respectively, under the same signal assumptions. Another interesting feature of our model is that, for the same $B^+\to K^+S$ rate, the predicted branching fraction for $\Upsilon(3S)\to\gamma S$ at BP2 is approximately $2.5$ times larger than that of a conventional Higgs portal. However, the predicted branching fraction of $5.2\times10^{-9}$ remains well below current experimental sensitivity.

\section{Conclusions}\label{sec:conclusion}
We have investigated the production of a light CP-even singlet through a charged-Higgs penguin in a Type-Y 2HDM. We have shown that a hierarchical singlet portal can suppress mixing with the SM-like Higgs while maintaining a sizeable $SH^+H^-$ interaction. For heavy Higgs masses in the range $0.8$--$1\,\mathrm{TeV}$, the direct charged-Higgs contribution can account for approximately $78$--$86\%$ of the signed $b\to sS$ amplitude at the chosen boundary scale. We have also examined the radiative stability of the portal hierarchy, the vacuum structure, and possible mechanisms for invisible scalar decays.

Although the model reproduces the reference two-body rate favored by Belle II, this interpretation is in strong tension with the neighboring Belle limits, independently of the underlying production mechanism. Our reference mass of $2.10\gev$ lies within the Belle vetoed region, and its experimental status remains unresolved. Our collider analysis identifies promising benchmark points for future heavy-Higgs searches, although their full experimental viability remains to be established. More generally, our results demonstrate that charged-Higgs-mediated production can substantially modify the conventional relationship between light-scalar production and Higgs mixing, irrespective of the ultimate interpretation of the Belle II excess.

\begin{acknowledgments}
We thank Nikolaos Rompotis for helpful correspondence on heavy-Higgs production and for clarifying the use of 2HDMC for branching fractions and SusHi for gluon-fusion cross sections in recent ATLAS analyses. We also acknowledge Xiaohu Sun, whom we contacted about 2HDM production inputs, and Phillip Urquijo for our inquiry about the Belle search for invisible particles. We thank Daniel Marcantonio for identifying the neighboring numerical Belle limit and clarifying the veto backgrounds and the mass-resolution study.

\textit{The use of AI disclosure}: OpenAI ChatGPT was used to assist with literature comparison, manuscript drafting, development of numerical scripts, and verification checks; however, all results were verified by the author, who takes full responsibility for the content.
\end{acknowledgments}

\section*{Data and Software Availability}
The numerical code, benchmark data, and supporting material used in this work are publicly available at
\url{https://github.com/fayez0/Belle-II-Anomaly}.
\appendix
\section{Benchmark reconstruction}\label{app:inputs}
The quadratic parameters of the scalar potential follow from the electroweak tadpole conditions and Eq.~\eqref{eq:mss}. For the lattice-input-refitted BP2, $\eta_1=-18.383\gev$ gives $(\mu_{11},\mu_{22},\mu_{12})\simeq(-0.0458,-18.338,0.917)\gev$. The remaining parameters are $m_{11}^2\simeq6.306\times10^5\gev^2$, $m_{22}^2\simeq-6.248\times10^3\gev^2$, $m_{12}^2\simeq3.192\times10^4\gev^2$, $t\simeq1.390\times10^3\gev^3$, and $m_{s0}^2\simeq1.467\gev^2$. The normalized light-state Yukawa couplings are $(\xi_u,\xi_d,\xi_\ell)\simeq(0.70,7.77,0.70)\times10^{-3}$. Notice that $\xi_d$ receives an additional term proportional to $a_2\zeta_d$; suppressing the Higgs overlap $a_1$ therefore does not suppress all visible Yukawa couplings equally.

For completeness, the singlet component of the exactly normalized eigenvector is
\begin{equation}
a_3=\left[1+\frac{(v\mu_{11})^2}{(m_h^2-m_S^2)^2}
+\frac{(v\mu_{12})^2}{(M^2-m_S^2)^2}\right]^{-1/2}.\label{eq:a3}
\end{equation}
The principal benchmarks are BP1, BP2 and BP3; BP4 is an additional collider comparison point. The labels distinguish the principal benchmark, the stronger-dominance example, the heavier point, and the additional collider interpolation.

\section{Scalar-penguin matching checks}\label{app:matching}
\begin{figure*}[p]
\centering
\includegraphics[width=\textwidth,height=0.79\textheight,keepaspectratio]{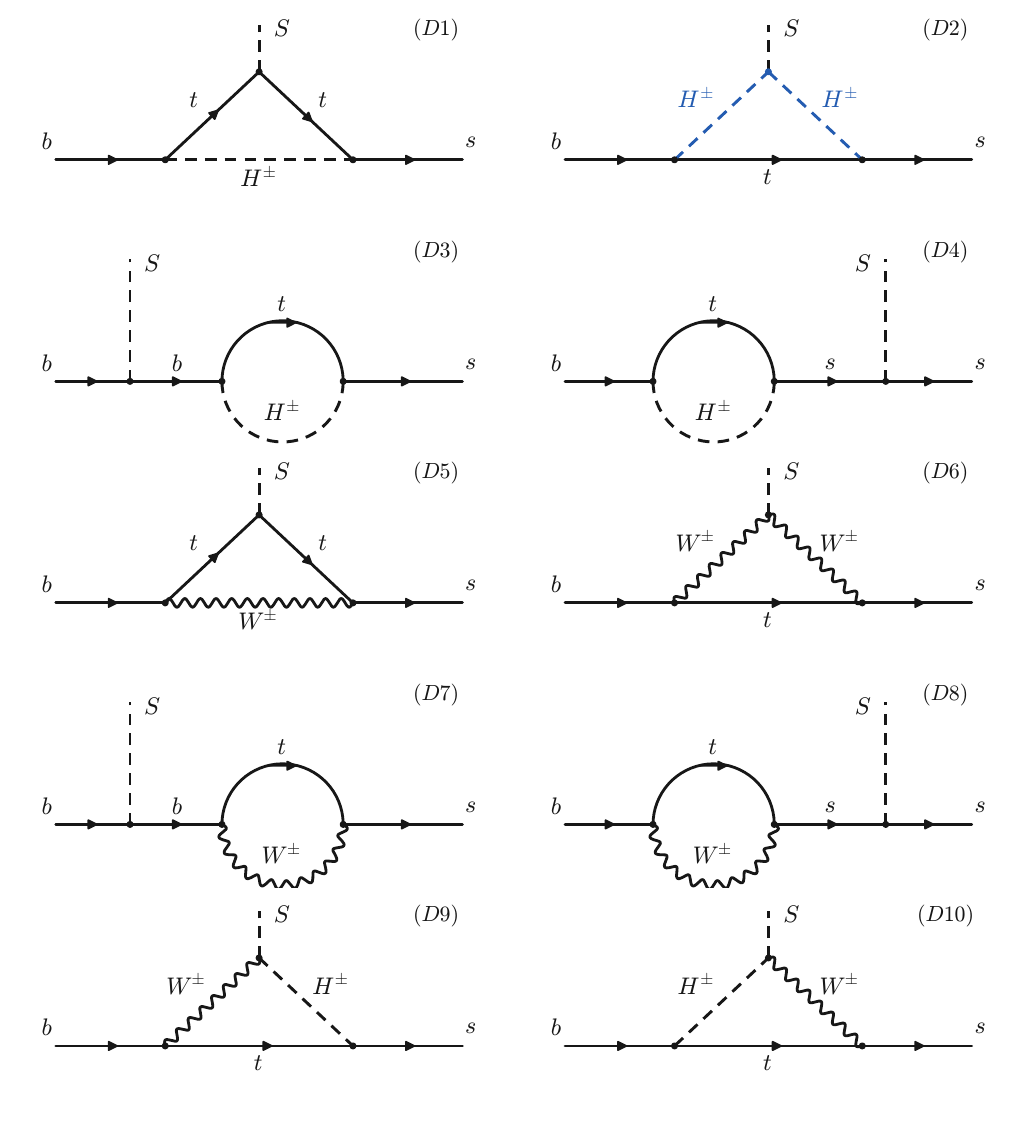}
\caption{One-loop scalar-penguin and external-leg topologies for $b\to sS$ in unitary gauge, in the ordering of diagrams 5.1--5.10 of Ref.~\cite{Arnan:2017lxi}. The charged-Higgs propagators in (D2), which gives the direct trilinear contribution studied in this work, are highlighted in blue. Diagrams (D4), (D7), and (D8) vanish at the order used in the matching.}
\label{fig:unitary_penguins}
\end{figure*}

Figure~\ref{fig:unitary_penguins} shows the ten unitary-gauge topologies entering the scalar-penguin matching in Eq.~\eqref{eq:K}, in the top-quark approximation. We follow the ordering of Fig.~5 of Ref.~\cite{Arnan:2017lxi}, replacing the neutral-scalar propagator and its decay to leptons by the external state $S$. Diagrams (D1) and (D5) describe emission from the internal top quark, (D2) and (D6) from the charged-Higgs and $W$ lines, respectively, and (D9) and (D10) involve the mixed $SH^\pm W^\mp$ vertex. Diagrams (D3), (D4), (D7), and (D8) describe emission adjacent to the flavor-changing quark self-energy.

At the order retained in the matching, diagrams (D4), (D7), and (D8) give zero, as follows from Eqs.~(92) and (95) of Ref.~\cite{Arnan:2017lxi}. Diagram (D2) gives the term $-2v^2g_0\lambda_S/m_W^2$, while the remaining nonvanishing diagrams combine into $g_1a_1+g_2a_2$. In particular, (D1), (D3), and (D5) contain the scalar Yukawa factors $\xi_f^S=a_1+a_2\zeta_f$, (D6) is proportional to the $SWW$ coupling and hence to $a_1$, and (D9) and (D10) are proportional to the $SH^\pm W^\mp$ coupling and hence to $a_2$. The individual diagrams need not be finite; the matching uses their ultraviolet-finite sum in the natural-flavor-conserving model. The additional charged-Goldstone diagrams of Ref.~\cite{Arnan:2017lxi} are absent in unitary gauge.

For comparison with the gaugeless description, the couplings to the charged Goldstones and charged Higgs bosons follow from the physical light-state eigenvector. Denoting the coefficients of $SX^+Y^-$ by $C_{XY}$, we obtain
\begin{align}
C_{GG}&=\frac{m_S^2a_1}{v},\qquad C_{HH}=C_{SHH},\notag\\
C_{GH}&=-\frac{(M^2-m_S^2)a_2}{v}.\label{eq:goldstones}
\end{align}
These relations are consistent with the singlet scalar-penguin treatment of Ref.~\cite{Kachanovich:2020}. The diagrams include emission from the top quark, either charged scalar, and the external bottom quark adjacent to the flavor-changing self-energy. Terms linear in the incoming and outgoing external momenta are retained until the equations of motion have been applied.

The finite matching functions used throughout are those of Ref.~\cite{Arnan:2017lxi}. In particular, for real $\zeta_f$ the auxiliary functions enter through
\begin{align}
g_1={}&-\frac34+\zeta_d\zeta_u\frac{x_t}{d}\left(1-\frac{x_H}{d}\ln\frac{x_H}{x_t}\right)\notag\\
&+\zeta_u^2\frac{x_t}{2d^2}\left(\frac{x_H+x_t}{2}-\frac{x_Hx_t}{d}\ln\frac{x_H}{x_t}\right),\\
g_2={}&\zeta_d(1+\zeta_d\zeta_u)f_1+\zeta_d\zeta_u^2(f_2+f_3)\notag\\
&+\zeta_u^3(f_4-f_5)+\zeta_u(f_6-f_7),
\end{align}
where $f_i(x_t,x_H)$ are defined in Eqs.~(101)--(107) of that reference. For BP2, the full expressions give $(g_0,g_1,g_2)=(0.00227172,-0.649515,0.0795135)$ with $v=246.22\gev$, $m_W=80.379\gev$ and $\overline m_t=163\gev$. The signed shares are $0.864712$, $0.127631$, and $0.007658$. No amplitude-share input is used to determine the loop functions.

An additional check of the closed form uses the finite Feynman-parameter integral
\begin{equation}
g_0=\frac{m_W^2}{4}\int_0^1\!\dd x\,
\frac{-\zeta_u\zeta_d x+\tfrac12\zeta_u^2x^2}{(1-x)m_t^2+xM^2}.\label{eq:g0integral}
\end{equation}
Direct numerical integration agrees with Eq.~\eqref{eq:g0}, including the relative sign between its two Yukawa structures. This tests the evaluation of the loop function independently of the logarithmic transcription; it is not an independent complete gauge-theory matching calculation.

\section{Tree-level vacuum classification}\label{app:vacuum}
For the quartics of Eq.~\eqref{eq:quartics}, let $\mathcal R=|\Phi_1|^2+|\Phi_2|^2\ge0$ and write the doublet quadratic terms as $\Phi^\dagger Q(s)\Phi$, with a real symmetric $2\times2$ matrix $Q(s)$. Defining $\lambda=m_h^2/v^2$ and denoting the lower eigenvalue of $Q(s)$ by $q_-(s)$, minimization over the doublet direction and norm gives the reduced potential
\begin{equation}
V_{\rm red}(s)=\begin{cases}
V_s(s),&q_-(s)\ge0,\\
V_s(s)-q_-^2(s)/(2\lambda),&q_-(s)<0.
\end{cases}\label{eq:reduced}
\end{equation}
The reduction is exact for this special quartic structure. The stationary-point analysis additionally checks the other eigenvalue branch wherever it exists and the zero-doublet branch.

Writing $q_\pm=m\pm\sqrt D$, with $m=(Q_{11}+Q_{22})/2$ and $D=[(Q_{11}-Q_{22})/2]^2+Q_{12}^2$, the stationary equation on a nonzero-doublet branch takes the form $A\pm B/\sqrt D=0$, where
\begin{equation}
A=V_s'-\frac{mm'+D'/2}{\lambda},\qquad
B=\frac{2m'D+mD'}{2\lambda}.\label{eq:AB}
\end{equation}
Each stationary point must therefore satisfy $A^2D-B^2=0$. We isolate the real roots of this degree-eight polynomial using exact rational arithmetic on the stated decimal benchmark inputs. Every candidate is then tested against the original unsquared equation and the condition $q_\pm<0$, removing roots introduced by squaring. For BP1, BP2, BP3, BP4 and the $r=1\%$ BP2 deformation, the polynomial has two real roots, of which only $s=0$ satisfies an existing nonzero-doublet branch. The doublet-free equation has one real root, with energy strictly above the electroweak value. The supplied root-isolation and sign-test code certifies these statements for the specified rational inputs.

The matrix $Q(s)$ is nondegenerate at the relevant roots, forcing the nonzero doublet components at each stationary point into the same eigenvector direction. Consequently, no additional charge- or CP-breaking stationary point arises for these benchmark inputs. Together with boundedness from below and a positive physical scalar Hessian, the classification establishes the electroweak vacuum as the unique tree-level global minimum. The one-loop multistart calculation uses a different, gauge-fixed potential in the CP-even subspace and does not constitute an extension of this exact tree-level statement.

\section{Auxiliary decay observables and numerical conventions}\label{app:auxiliary}
The auxiliary low-energy observables quoted in Secs.~\ref{sec:invisible} and \ref{sec:tests} are computed with the following explicit leading-order prescriptions. The final heavy-Higgs rate comparison instead uses the QCD-corrected calculations specified in Sec.~\ref{sec:collider}.

For the SM-like neutral CP-even eigenstate $h=\sum_i u_i(h_1,h_2,s)_i$ and the light state $S=\sum_i a_i(h_1,h_2,s)_i$, let $T_{ijk}$ denote the third derivatives of the tree-level scalar potential in Eq.~\eqref{eq:potential} at its electroweak vacuum. With $V\supset g_{hSS}hS^2/2$, the exact tree-level mass-basis trilinear is
\begin{equation}
 g_{hSS}=\sum_{ijk}u_i a_j a_k T_{ijk}.
 \label{eq:fullhss}
\end{equation}
Writing $(1,2,3)\equiv(h_1,h_2,s)$, its nonzero independent cubic-tensor entries for the chosen aligned quartics are
\begin{align}
T_{111}&=3\lambda v, &T_{122}&=\lambda v,\notag\\
T_{113}&=\mu_{11},&T_{223}&=\mu_{22},&T_{123}&=\mu_{12},\notag\\
T_{133}&=\kappa_{11}v,&T_{233}&=\kappa_{12}v,
\label{eq:hsscubics}
\end{align}
with $\kappa_{11}=\kappa_1c_\beta^2+\kappa_2s_\beta^2$ and $\kappa_{12}=(\kappa_2-\kappa_1)s_\beta c_\beta$; $T_{333}=6\mu_3=0$ at the chosen boundary. The numerical calculation diagonalizes the full tree-level CP-even $3\times3$ mass matrix, not merely the leading $h_1$--$s$ subblock. The widths are
\begin{align}
\Gamma(h\to\chi\bar\chi)&=\frac{y_\chi^2|u_3|^2m_h}{8\pi}\left(1-\frac{4m_\chi^2}{m_h^2}\right)^{3/2},\notag\\
\Gamma(h\to SS)&=\frac{|g_{hSS}|^2}{32\pi m_h}\left(1-\frac{4m_S^2}{m_h^2}\right)^{1/2},\notag\\
\BR(h\to\mathrm{inv})&=\frac{\Gamma(h\to\chi\bar\chi)+\Gamma(h\to SS)}{\Gamma_h^{\rm SM}+\Gamma(h\to\chi\bar\chi)+\Gamma(h\to SS)}.
\label{eq:hinvfull}
\end{align}
Here $\Gamma_h^{\rm SM}=4.1\times10^{-3}\gev$, $y_\chi=0.1$, and $(m_S,m_\chi)=(2.1,0.3)\gev$; $S\to\chi\bar\chi$ is assumed effectively invisible. For BP2 the mass-basis calculation gives $g_{hSS}=0.02402\gev$, $\Gamma(h\to SS)=4.58\times10^{-8}\gev$ and $\Gamma(h\to\chi\bar\chi)=2.58\times10^{-8}\gev$, hence $\BR(h\to\mathrm{inv})=1.75\times10^{-5}$. The approximation $g_{hSS}=\kappa_{11}v$, which omits mixing-induced cubic interactions, instead gives $1.80\times10^{-5}$. Both are strictly tree-level scalar-potential estimates, not full loop-corrected Higgs decay predictions.

For radiative quarkonium decay, we use a Wilczek-type estimate~\cite{Wilczek:1977}; a modern discussion of light-scalar meson production and quarkonium constraints is given in Ref.~\cite{Kling:2023},
\begin{equation}
\begin{split}
\BR(\Upsilon(3S)\to\gamma S)=&\;\BR(\Upsilon(3S)\to\mu^+\mu^-)\frac{G_F(m_b^{\Upsilon})^2}{\sqrt2\pi\alpha}\,(\xi_b^S)^2\\
&\times\left(1-\frac{m_S^2}{m_{\Upsilon(3S)}^2}\right)F_{\rm QCD}.
\end{split}\label{eq:upsformula}
\end{equation}
We use $\BR(\Upsilon(3S)\to\mu^+\mu^-)=0.0218$, $m_b^{\Upsilon}=4.8\gev$, $m_{\Upsilon(3S)}=10.3552\gev$, $\alpha^{-1}=137.036$, and the illustrative constant correction $F_{\rm QCD}=0.5$. The dimensionless Yukawa modifier $\xi_b^S=a_1+a_2\zeta_d\simeq7.77\times10^{-3}$ is defined as the ratio to the SM bottom Yukawa in the same mass convention, and is therefore independent of that common convention at tree level. The mass $m_b^{\Upsilon}$ is a pole-like, low-scale quarkonium-model parameter, whereas $m_b=2.65\gev$ in Eq.~\eqref{eq:heavyLOmass} is a fixed running-mass proxy for heavy-Higgs widths at a much higher scale. With the stated quarkonium prescription, Eq.~\eqref{eq:upsformula} gives $\BR(\Upsilon(3S)\to\gamma S)\simeq5.24\times10^{-9}$.

Given the approximate treatment of quarkonium and QCD corrections, this branching fraction should be regarded as an order-of-magnitude estimate. When the $\chi$ daughters would decay to visible particles, our illustrative \emph{joint} escape probability is
\begin{align}
P_{\rm esc}={}&\frac1{8\pi}\int_{-1}^1\!d\cos\theta_B
\int_{-1}^1\!d\cos\theta_\chi
\int_0^{2\pi}\!d\varphi\notag\\
&\times\exp\!\left[-\frac{L_{\rm det}}{c\tau_\chi}\left(\frac1{(\beta\gamma)_{\chi_+}}
+\frac1{(\beta\gamma)_{\chi_-}}\right)\right].
\label{eq:escapeexplicit}
\end{align}
We assume a constant spherical escape distance $L_{\rm det}=3\,\mathrm m$, an isotropic $B\to KS$ decay of a $B$ at rest in the $\Upsilon(4S)$ center-of-mass frame, and laboratory $\Upsilon(4S)$ boost $(\beta\gamma)_{\Upsilon(4S)}=0.28$. The $\chi_\pm$ laboratory boosts follow from successive boosts from the $S$ rest frame; at the benchmark $\gamma_S\simeq1.445$ in the $B$ rest frame. Numerically integrating over the three angular variables using 48 Gauss--Legendre quadrature points per variable, we obtain $P_{\rm esc}=0.60397$ and $0.94992$ for $\tau_\chi=10^{-8}$ and $10^{-7}\,\mathrm{s}$. 

For an analytical leading-order check of the neutral heavy-Higgs fermionic widths, one may use
\begin{align}
\Gamma(H/A\to f\bar f)&=\frac{N_cG_FM}{4\sqrt2\pi}\,
 m_f^2\zeta_f^2\,\beta_f^{\,p},\notag\\
\beta_f&=\sqrt{1-4m_f^2/M^2},\qquad
p=\begin{cases}3 &(H),\\1 &(A).\end{cases}
\label{eq:heavyLOmass}
\end{align}
For the displayed leading-order numbers we use fixed quark-mass proxies $m_b=2.65\gev$ and $m_t=153\gev$ and $m_\tau=1.77686\gev$. The inputs are \emph{not} pole masses, and they are not separately evolved from $M=800$ to $1000\gev$. In particular, the fixed $m_t=153\gev$ collider-width proxy is intended to approximate a running top mass at the heavy-Higgs scale, whereas the flavor matching in Sec.~\ref{sec:flavor} uses $\overline m_t(m_t)=163\gev$ at the top scale; these prescriptions are not a common higher-order mass-renormalization scheme. For BP2, this gives $\Gamma_H^f\simeq4.50\gev$ and a fermionic-only $b\bar b$ branching fraction near $0.984$. These fixed-mass values are retained only as transparent analytical checks. They are not used in Tables~\ref{tab:neutralV24} and \ref{tab:chargedV24}, which instead use the actual 2HDMC branching fractions with the additional singlet widths.

\section{Neutrino-portal decay and thermal diagnostics}\label{app:cosmo}
The neutral-fermion mass term is $-(\bar\nu_{\tau L}m_D+\bar\chi_Lm_{\chi0})\chi_R+\hcs$. Defining $c_N=m_{\chi0}/m_\chi$ and $s_N=m_D/m_\chi$, the heavy and light left-handed states are $N_L=s_N\nu_{\tau L}+c_N\chi_L$ and $\nu'_L=c_N\nu_{\tau L}-s_N\chi_L$. The right-handed heavy component is $N_R=\chi_R$. The weak neutral current contains the transition coupling $s_Nc_N$; we keep the leading order in $u=s_N^2$. The singlet Yukawa contains $-y_\chi s(c_N\bar N_L-s_N\bar\nu'_L)N_R+\hcs$. This explicitly exhibits the suppression of the new off-diagonal scalar decay and the absence of a stable massive daughter.

For $\ell=e,\mu$, the Dirac neutral-current three-body width in the pure tau-mixing limit can be written as~\cite{Bondarenko:2018}
\begin{equation}
 \Gamma_{\nu\ell\ell}=\frac{G_F^2m_\chi^5 u}{192\pi^3}
 \left[(g_L^2+g_R^2)F(z)+g_Lg_R G(z)\right],
\end{equation}
with $z=m_\ell^2/m_\chi^2$, $g_L=-1/2+s_W^2$, $g_R=s_W^2$, $w=\sqrt{1-4z}$, and
\begin{align}
 F(z)&=(1-14z-2z^2-12z^3)w\notag\\
 &\quad+12z^2(z^2-1)\mathcal L_z,\\
 G(z)&=4z(2+10z-12z^2)w\notag\\
 &\quad+24z^2(1-2z+2z^2)\mathcal L_z,\\
  \mathcal L_z&=\ln\frac{4z^2}{[1-3z+(1-z)w](1+w)}.
\end{align}
The inputs are $G_F=1.1663787\times10^{-5}\,\mathrm{GeV}^{-2}$, $f_\pi=0.1302\gev$, $m_{\pi^0}=0.134977\gev$, $s_W^2=0.23122$ and $\hbar=6.582119569\times10^{-25}\,\mathrm{GeV\,s}$. The decay widths in Table~\ref{tab:hnl} include all four indicated channels but omit the small-threshold two-pion channel and radiative modes, and the possible off-shell scalar contribution. We use the single-Dirac-particle convention of Ref.~\cite{Bondarenko:2018}, without the Majorana doubling of charge-conjugate channels. The antiparticle has the same width and is counted separately in the abundance. The plotted escape probability uses three independent angular variables, including the azimuth about the $S$ flight direction, normalized by $1/(8\pi)$ in $\dd\cos\theta_B\,\dd\cos\theta_\chi\,\dd\varphi$. We verified the numerical convergence of the angular integration by increasing the number of Gauss--Legendre quadrature points from 24 to 48 per variable, finding no change in the quoted results.

For the thermal calculation, $n$ counts both $N$ and $\bar N$ ($g_N=4$). In the Maxwell--Boltzmann, kinetic-equilibrium approximation,
\begin{align}
 n_{\rm eq}&=\frac{g_Nm_\chi^2T}{2\pi^2}K_2(x),\quad x=m_\chi/T,\\
 \dot n+3Hn&=-\Gamma\frac{K_1(x)}{K_2(x)}(n-n_{\rm eq}).\label{eq:hnlboltz}
\end{align}
The Bessel ratio is the thermal average of the inverse Lorentz factor. The inverse-decay term enforces detailed balance at zero chemical potential in a common-temperature bath; omitting it could give artificially small late abundances. For a fixed radiation background with constant $g_*=g_{*s}=10.75$, $s_{\rm rad}=2\pi^2g_{*s}T^3/45$ and $H=1.66\sqrt{g_*}T^2/M_{\rm Pl}$, Eq.~\eqref{eq:hnlboltz} yields
\begin{equation}
 \frac{\dd Y}{\dd x}=-\frac{\Gamma K_1(x)}{HxK_2(x)}(Y-Y_{\rm eq}).
\end{equation}
To test the efficiency of the depletion mechanism, we initialize the evolution at $x=3$ with the relativistic Maxwell--Boltzmann equilibrium yield, $Y_{\rm ini}=45g_N/(2\pi^4g_{*s})\simeq0.08595$. This is deliberately larger than the equilibrium yield at that temperature, $Y_{\rm eq}(3)=0.02379$. The initial abundance is treated as an input, since its determination requires modeling the earlier thermal history. Setting $\Gamma=\Gamma_{\nu\pi^0}$ and evolving from $Y_{\rm eq}(3)$ instead gives $Y(10\,\mathrm{MeV})=1.62\times10^{-7}$. Using the four-mode width with the large initial density gives $7.78\times10^{-8}$ in the fixed background. 

\begin{figure}[!t]\centering
\includegraphics[width=\columnwidth]{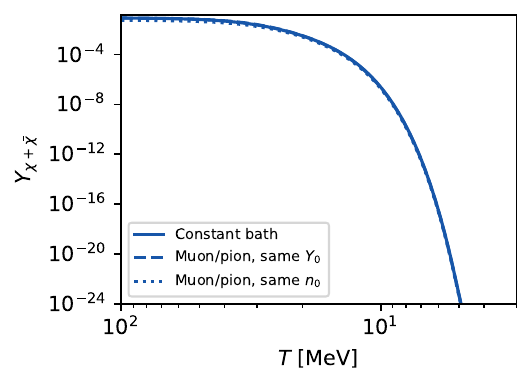}
\caption{Evolution of the heavy neutral lepton abundance $Y$ as a function of temperature. We compare the constant-$g_*$ approximation with a thermal bath that includes the mass-dependent contributions of muons and pions to the equation of state. The latter calculation is performed using either the same initial yield $Y_0$ or the same initial number density $n_0$ as in the constant-$g_*$ case, to assess the sensitivity of the depletion mechanism to the thermal bath and the initial conditions.}\label{fig:eos}
\end{figure}

To account for the effects of the heavy neutral leptons on the expansion rate of the Universe and the energy released into the thermal bath through their decays, we now solve the Boltzmann equation together with the Friedmann equation and the equation for total energy conservation. In the energy-conserving version we retain $\rho_N=n\bar E$ and $p_N=nT$, with $\bar E=m_\chi K_1/K_2+3T$. The common bath has $\rho_b=\pi^2g_* T^4/30$ and $p_b=\rho_b/3$. Combining Eq.~\eqref{eq:hnlboltz} with total energy conservation and the Friedmann equation gives
\begin{align}
 H^2&=\frac{8\pi}{3M_{\rm Pl}^2}(\rho_b+n\bar E),\\
 (\rho_b'+n\bar E')\dot T&=-4H\rho_b-3HnT\notag\\
 &\quad+\bar E\,\Gamma\frac{K_1}{K_2}(n-n_{\rm eq}),
\end{align}
where primes are temperature derivatives. The assumed kinetic equilibrium transfers the required kinetic heat to the bath. We integrate in $\ln a$ with an implicit solver and positive number and temperature variables. The constant $g_*$ approximation is deliberately simple near the upper end of the integration, where muons and hadrons can contribute. The residual HNL energy at $10\,\mathrm{MeV}$ is small in both treatments; the minute yields at $5\,\mathrm{MeV}$ are order-of-magnitude screening results. The additional scalar interactions, SM weak scatterings and neutrino spectra are not included. For the equation-of-state sensitivity we generalize the bath to $\rho_b(T),p_b(T)$, replace $-4H\rho_b$ by $-3H(\rho_b+p_b)$ in the temperature equation, and define the bath entropy density as $s_b=(\rho_b+p_b)/T$. The massive muons and pions are integrated with Fermi--Dirac and Bose--Einstein distributions, respectively. The three energy-conserving solutions are shown in Fig.~\ref{fig:eos}.

\section{Hadronic inputs and experimental status}\label{app:sourceaudit}
At $m_S=2.10\gev$ the HPQCD Table~V scalar submatrix and covariance give $f_0(4.41\,\mathrm{GeV}^2)=0.37219\pm0.01031$. The Gaussian covariance propagation was checked analytically using the gradient of the $z$-expansion and against a seeded Monte Carlo of the correlated coefficients. The pole-mass--$\mathcal L$ correlation is implemented with the sign given in the published covariance table. For the mixed-input $K^*/K$ ratio the normalization-only uncertainty is about $0.19$, as stated in Eq.~\eqref{eq:Rpartialerror}.



\begin{thebibliography}{99}\footnotesize
\bibitem{BelleII:2023esi} Belle II Collaboration, ``Evidence for $B^+\to K^+\nu\bar\nu$ decays,'' Phys.\ Rev.\ D \textbf{109}, 112006 (2024) (\href{https://arxiv.org/abs/2311.14647}{2311.14647}).
\bibitem{Altmannshofer:2023hkn} W.~Altmannshofer, A.~Crivellin, H.~Haigh, G.~Inguglia, J.~Martin Camalich, ``Light new physics in $B\to K^{(*)}\nu\bar\nu$?,'' Phys.\ Rev.\ D \textbf{109}, 075008 (2024) (\href{https://arxiv.org/abs/2311.14629}{2311.14629}).
\bibitem{McKeen:2023} D.~McKeen, J.~N.~Ng, D.~Tuckler, ``Higgs portal interpretation of the Belle II $B^+\to K^+\nu\bar\nu$ measurement,'' Phys.\ Rev.\ D \textbf{109}, 075006 (2024) (\href{https://arxiv.org/abs/2312.00982}{2312.00982}).
\bibitem{He:2024} X.-G.~He, X.-D.~Ma, M.~A.~Schmidt, G.~Valencia, R.~R.~Volkas, ``Scalar dark matter explanation of the excess in the Belle II $B^+\to K^++$invisible measurement,'' JHEP 07 (2024) 168 (\href{https://arxiv.org/abs/2403.12485}{2403.12485}).
\bibitem{Datta:2023} A.~Datta, D.~Marfatia, and L.~Mukherjee, ``$B\to K\nu\bar\nu$, MiniBooNE, and muon $g-2$ anomalies from a dark sector,'' Phys.\ Rev.\ D \textbf{109}, L031701 (2024) (\href{https://arxiv.org/abs/2310.15136}{2310.15136}).
\bibitem{Bolton:2025a} P.~D.~Bolton, S.~Fajfer, J.~F.~Kamenik, M.~Novoa-Brunet, ``Impact of new invisible particles on $B\to K^{(*)}E_{\rm miss}$ observables,'' Phys.\ Rev.\ D \textbf{112}, 035010 (2025) (\href{https://arxiv.org/abs/2503.19025}{2503.19025}).
\bibitem{Bolton:2025b} P.~D.~Bolton, J.~F.~Kamenik, M.~Novoa-Brunet, ``Dark light shining on $B\to K^{(*)}E_{\rm miss}$,'' Phys.\ Rev.\ D \textbf{113}, 115001 (2026) (\href{https://arxiv.org/abs/2512.16999}{2512.16999}).
\bibitem{BelleII:2025lik} Belle II Collaboration, ``Model-agnostic likelihood for the reinterpretation of the $B^+\to K^+\nu\bar\nu$ measurement at Belle II,'' Phys.\ Rev.\ D \textbf{112}, 092016 (2025) (\href{https://arxiv.org/abs/2507.12393}{2507.12393}); \href{https://doi.org/10.17182/hepdata.166082}{HEPData}.
\bibitem{Gartner:2026} L.~G\"artner, N.~Krug, T.~Kuhr, M.~A.~Schmidt, S.~Stefkova, B.~Yabsley, ``Constraints on invisible $B^+\to K^+X$ decays from the Belle II $B^+\to K^+\nu\bar\nu$ measurement,'' Phys.\ Rev.\ D \textbf{114}, 032003 (2026) (\href{https://arxiv.org/abs/2602.09666v3}{2602.09666v3}).
\bibitem{Belle:2026FIP} Belle and Belle II Collaborations, ``Search for feebly interacting particles in $B$ decays with missing energy at Belle,'' Phys.\ Rev.\ Lett.\ \textbf{136}, 231802 (2026) (\href{https://arxiv.org/abs/2601.07104v1}{2601.07104v1}); \href{https://doi.org/10.17182/hepdata.179653.v1}{HEPData}.
\bibitem{Belle:Table3} Belle and Belle II Collaborations, HEPData Table~3, ``Fig. 2: $\mathcal B(B^+\to K^+X)$ limits (90\% CL),'' \href{https://doi.org/10.17182/hepdata.179653.v1/t3}{HEPData record} (2026).
\bibitem{Marcantonio:thesis} D.~Marcantonio, \emph{A Flavour Search for Invisible Particles at Belle}, Ph.D. thesis, University of Melbourne (2025), BELLE2-PTHESIS-2026-028, Fig.~5.7, \href{https://docs.belle2.org/pub_data/documents/5360/}{public thesis record (2026)}.
\bibitem{Marcantonio:2026pc} D.~Marcantonio, private communication (10 December 2026).
\bibitem{Kachanovich:2020} A.~Kachanovich, U.~Nierste, and I.~Ni\v{s}and\v{z}i\'c, ``Higgs portal to dark matter and $B\to K^{(*)}$ decays,'' Eur.\ Phys.\ J.\ C \textbf{80}, 669 (2020) (\href{https://arxiv.org/abs/2003.01788}{2003.01788}).
\bibitem{Ovchynnikov:2023} M.~Ovchynnikov, M.~A.~Schmidt, T.~Schwetz, ``Complementarity of $B\to K^{(*)}\mu\bar\mu$ and $B\to K^{(*)}+{\rm inv}$ for searches of GeV-scale Higgs-like scalars,'' Eur.\ Phys.\ J.\ C \textbf{83}, 791 (2023) (\href{https://arxiv.org/abs/2306.09508}{2306.09508}).
\bibitem{Arnan:2017lxi} P.~Arnan, D.~Be\v{c}irevi\'c, F.~Mescia, O.~Sumensari, ``Two Higgs doublet models and $b\to s$ exclusive decays,'' Eur.\ Phys.\ J.\ C \textbf{77}, 796 (2017) (\href{https://arxiv.org/abs/1703.03426}{1703.03426}).
\bibitem{Arco:2023} F.~Arco, S.~Heinemeyer, M.~J.~Herrero, ``Role of $\lambda_{hH^+H^-}$ in Higgs boson decays $h\to bs$ in the 2HDM,'' Phys.\ Rev.\ D \textbf{108}, 095047 (2023) (\href{https://arxiv.org/abs/2306.07958}{2306.07958}).
\bibitem{Hodgkinson:2008} R.~N.~Hodgkinson and A.~Pilaftsis, ``Supersymmetric Higgs singlet effects on $B$-meson FCNC observables at large $\tan\beta$,'' Phys.\ Rev.\ D \textbf{78}, 075004 (2008) (\href{https://arxiv.org/abs/0807.4167}{0807.4167}).
\bibitem{Bell:2017portal} N.~F.~Bell, G.~Busoni, and I.~W.~Sanderson, ``Two Higgs doublet dark matter portal,'' JCAP \textbf{01} (2018) 015 (\href{https://arxiv.org/abs/1710.10764}{1710.10764}).
\bibitem{Muhlleitner:2016} M.~M\"uhlleitner, M.~O.~P.~Sampaio, R.~Santos, and J.~Wittbrodt, ``The N2HDM under theoretical and experimental scrutiny,'' JHEP \textbf{03} (2017) 094 (\href{https://arxiv.org/abs/1612.01309}{1612.01309}).
\bibitem{Delaunay:2025} C.~Delaunay, T.~Kitahara, Y.~Soreq, and J.~Zupan, ``Light scalar beyond the Higgs mixing limit,'' JHEP \textbf{10} (2025) 222 (\href{https://arxiv.org/abs/2501.16477}{2501.16477}).
\bibitem{Hiller:2004} G.~Hiller, ``$b$-physics signals of the lightest CP-odd Higgs boson in the next-to-minimal supersymmetric standard model at large $\tan\beta$,'' Phys.\ Rev.\ D \textbf{70}, 034018 (2004) (\href{https://arxiv.org/abs/hep-ph/0404220}{hep-ph/0404220}).
\bibitem{DomingoEllwanger:2007} F.~Domingo and U.~Ellwanger, ``Updated constraints from $B$ physics on the MSSM and the NMSSM,'' JHEP \textbf{12} (2007) 090 (\href{https://arxiv.org/abs/0710.3714}{0710.3714}).
\bibitem{Domingo:2015} F.~Domingo, ``Update of the flavour-physics constraints in the NMSSM,'' Eur.\ Phys.\ J.\ C \textbf{76}, 452 (2016) (\href{https://arxiv.org/abs/1512.02091}{1512.02091}).
\bibitem{Gao:2025} X.~Gao, U.~Nierste, ``$B\to K$ + axion-like particles: effective versus UV-complete models and enhanced two-loop contributions,'' Phys.\ Rev.\ D \textbf{112}, 055008 (2025) (\href{https://arxiv.org/abs/2506.14876}{2506.14876}).
\bibitem{He:2025} X.-G.~He, X.-D.~Ma, J.~Tandean, G.~Valencia, ``$B\to K$+invisible, dark matter, and CP violation in hyperon decays,'' JHEP 07 (2025) 078 (\href{https://arxiv.org/abs/2502.09603}{2502.09603}).
\bibitem{HPQCD:2023} W.~G.~Parrott, C.~Bouchard, and C.~T.~H.~Davies (HPQCD Collaboration), ``$B\to K$ and $D\to K$ form factors from fully relativistic lattice QCD,'' Phys.\ Rev.\ D \textbf{107}, 014510 (2023) (\href{https://arxiv.org/abs/2207.12468}{2207.12468}).
\bibitem{Ball:2004ye} P.~Ball and R.~Zwicky, ``New results on $B\to\pi,K,\eta$ decay form factors from light-cone sum rules,'' Phys.\ Rev.\ D \textbf{71}, 014015 (2005) (\href{https://arxiv.org/abs/hep-ph/0406232}{hep-ph/0406232}).
\bibitem{Ball:2004rg} P.~Ball and R.~Zwicky, ``$B_{d,s}\to\rho,\omega,K^*,\phi$ decay form factors from light-cone sum rules revisited,'' Phys.\ Rev.\ D \textbf{71}, 014029 (2005) (\href{https://arxiv.org/abs/hep-ph/0412079}{hep-ph/0412079}).
\bibitem{Berezhnoy:2025} A.~Berezhnoy, W.~Lucha, D.~Melikhov, ``Probing vector- versus scalar-mediator dark-matter scenarios in $B\to(K,K^*)M_X$ decays,'' Eur.\ Phys.\ J.\ Plus \textbf{141}, 495 (2026) (\href{https://arxiv.org/abs/2507.10801}{2507.10801}).
\bibitem{Misiak:2026} M.~Misiak \emph{et al.}, ``The Inclusive $\overline B\to X_s\gamma$ Decay Rate with Higher Precision,'' (\href{https://arxiv.org/abs/2608.29863}{2608.29863}) (2026).
\bibitem{Abumusabh:2026} M.~Abumusabh, G.~Dujany, D.~Guadagnoli, M.~Reboud, and C.~Toni, ``The $B^+\to K^+\nu\bar\nu$ decay as a QCD axion search: comparing reinterpretation approaches,'' (\href{https://arxiv.org/abs/2606.20525}{2606.20525}) (2026).
\bibitem{Li:2024} J.~Li, H.~Song, S.~Su, W.~Su, ``Charged Higgs search in 2HDM,'' JHEP 05 (2025) 063 (\href{https://arxiv.org/abs/2412.04572}{2412.04572}).
\bibitem{ATLAS:2021tb} ATLAS Collaboration, ``Search for charged Higgs bosons decaying into a top quark and a bottom quark at $\sqrt s=13$~TeV with the ATLAS detector,'' JHEP 06 (2021) 145 (\href{https://arxiv.org/abs/2102.10076}{2102.10076}).
\bibitem{CMS:SUS24001} CMS Collaboration, ``Search for bosons of an extended Higgs sector in b quark final states in proton-proton collisions at $\sqrt{s}=13$~TeV,'' JHEP \textbf{06} (2025) 144 (\href{https://arxiv.org/abs/2502.06568}{2502.06568}), CMS-SUS-24-001, \href{https://cms-results.web.cern.ch/cms-results/public-results/publications/SUS-24-001/}{CMS public results}.
\bibitem{ATLAS:2020zms} ATLAS Collaboration, ``Search for heavy Higgs bosons decaying into two tau leptons with the ATLAS detector using $pp$ collisions at $\sqrt s=13$~TeV,'' Phys.\ Rev.\ Lett.\ \textbf{125}, 051801 (2020) (\href{https://arxiv.org/abs/2002.12223}{2002.12223}).
\bibitem{Eriksson:2009} D.~Eriksson, J.~Rathsman, and O.~St\aa l, ``2HDMC---Two-Higgs-Doublet Model Calculator,'' Comput.\ Phys.\ Commun.\ \textbf{181}, 189 (2010) (\href{https://arxiv.org/abs/0902.0851}{0902.0851}).
\bibitem{Harlander:2012} R.~V.~Harlander, S.~Liebler, and H.~Mantler, ``SusHi: A program for the calculation of Higgs production in gluon fusion and bottom-quark annihilation in the Standard Model and the MSSM,'' Comput.\ Phys.\ Commun.\ \textbf{184}, 1605 (2013) (\href{https://arxiv.org/abs/1212.3249}{1212.3249}).
\bibitem{Harlander:2016} R.~V.~Harlander, S.~Liebler, and H.~Mantler, ``SusHi Bento: Beyond NNLO and the heavy-top limit,'' Comput.\ Phys.\ Commun.\ \textbf{212}, 239 (2017) (\href{https://arxiv.org/abs/1605.03190}{1605.03190}).
\bibitem{Buckley:2014} A.~Buckley \emph{et al.}, ``LHAPDF6: parton density access in the LHC precision era,'' Eur.\ Phys.\ J.\ C \textbf{75}, 132 (2015) (\href{https://arxiv.org/abs/1412.7420}{1412.7420}).
\bibitem{HarlandLang:2014} L.~A.~Harland-Lang, A.~D.~Martin, P.~Motylinski, and R.~S.~Thorne, ``Parton distributions in the LHC era: MMHT 2014 PDFs,'' Eur.\ Phys.\ J.\ C \textbf{75}, 204 (2015) (\href{https://arxiv.org/abs/1412.3989}{1412.3989}).
\bibitem{HarlandLang:2015alpha} L.~A.~Harland-Lang, A.~D.~Martin, P.~Motylinski, and R.~S.~Thorne, ``Uncertainties on $\alpha_S$ in the MMHT2014 global PDF analysis and implications for SM predictions,'' Eur.\ Phys.\ J.\ C \textbf{75}, 435 (2015) (\href{https://arxiv.org/abs/1506.05682}{1506.05682}).
\bibitem{Bonvini:2015} M.~Bonvini, A.~S.~Papanastasiou, and F.~J.~Tackmann, ``Resummation and Matching of $b$-quark Mass Effects in $b\bar bH$ Production,'' JHEP \textbf{11} (2015) 196 (\href{https://arxiv.org/abs/1508.03288}{1508.03288}).
\bibitem{Bonvini:2016} M.~Bonvini, A.~S.~Papanastasiou, and F.~J.~Tackmann, ``Matched predictions for the $b\bar bH$ cross section at the 13 TeV LHC,'' JHEP \textbf{10} (2016) 053 (\href{https://arxiv.org/abs/1605.01733}{1605.01733}).
\bibitem{HXSWG:bbH} LHC Higgs Working Group, ``Bottom-Quark Associated Higgs-Boson Production,'' \href{https://twiki.cern.ch/twiki/bin/view/LHCPhysics/LHCHWGBBH}{Working Group data} (accessed November 2026).
\bibitem{HXSWG:YR4} D.~de~Florian \emph{et al.} (LHC Higgs Cross Section Working Group), ``Handbook of LHC Higgs Cross Sections: 4. Deciphering the Nature of the Higgs Sector,'' CERN Yellow Reports: Monographs \textbf{2} (2017) (\href{https://arxiv.org/abs/1610.07922}{1610.07922}).
\bibitem{HXSWG:charged} LHC Higgs Working Group, ``Charged Higgs,'' heavy $13$-TeV Santander-matched grid of 5 February 2016, \href{https://twiki.cern.ch/twiki/bin/view/LHCPhysics/LHCHWGMSSMCharged}{Working Group data} (accessed November 2026).
\bibitem{Flechl:2014} M.~Flechl, R.~Klees, M.~Kr\"amer, M.~Spira, and M.~Ubiali, ``Improved cross-section predictions for heavy charged Higgs boson production at the LHC,'' Phys.\ Rev.\ D \textbf{91}, 075015 (2015) (\href{https://arxiv.org/abs/1409.5615}{1409.5615}).
\bibitem{Misiak:2017bgg} M.~Misiak and M.~Steinhauser, ``Weak radiative decays of the $B$ meson and bounds on $M_{H^\pm}$ in the two-Higgs-doublet model,'' Eur.\ Phys.\ J.\ C \textbf{77}, 201 (2017) (\href{https://arxiv.org/abs/1702.04571}{1702.04571}).
\bibitem{Misiak:2020} M.~Misiak, A.~Rehman, and M.~Steinhauser, ``Towards $\overline B\to X_s\gamma$ at the NNLO in QCD without interpolation in $m_c$,'' JHEP \textbf{06} (2020) 175 (\href{https://arxiv.org/abs/2002.01548}{2002.01548}).
\bibitem{BaBar:2008aby} BaBar Collaboration, ``Search for invisible decays of a light scalar in $\Upsilon(3S)\to\gamma A^0$,'' (\href{https://arxiv.org/abs/0808.0017}{0808.0017}).
\bibitem{LHCb:2016awg} LHCb Collaboration, ``Search for long-lived scalar particles in $B^+\to K^+\chi(\mu^+\mu^-)$ decays,'' Phys.\ Rev.\ D \textbf{95}, 071101 (2017) (\href{https://arxiv.org/abs/1612.07818}{1612.07818}).
\bibitem{ATLAS:2023tkt} ATLAS Collaboration, ``Combination of searches for invisible decays of the Higgs boson using 139 fb$^{-1}$ of proton-proton collision data at $\sqrt s=13$ TeV collected with the ATLAS experiment,'' Phys.\ Lett.\ B \textbf{842}, 137963 (2023) (\href{https://arxiv.org/abs/2301.10731}{2301.10731}).
\bibitem{Grygier:2017tzo} J.~Grygier \emph{et al.} (Belle Collaboration), ``Search for $B\to h\nu\bar\nu$ decays with semileptonic tagging at Belle,'' Phys.\ Rev.\ D \textbf{96}, 091101 (2017) (\href{https://arxiv.org/abs/1702.03224}{1702.03224}).
\bibitem{Wilczek:1977} F.~Wilczek, ``Decays of Heavy Vector Mesons into Higgs Particles,'' \href{https://journals.aps.org/prl/abstract/10.1103/PhysRevLett.39.1304}{Phys.\ Rev.\ Lett.\ \textbf{39}, 1304 (1977)}.
\bibitem{Kling:2023} F.~Kling, S.~Li, H.~Song, S.~Su, and W.~Su, ``Light Scalars at FASER,'' JHEP \textbf{08} (2023) 001 (\href{https://arxiv.org/abs/2212.06186}{2212.06186}).

\bibitem{Bondarenko:2018} K.~Bondarenko, A.~Boyarsky, D.~Gorbunov, and O.~Ruchayskiy, ``Phenomenology of GeV-scale Heavy Neutral Leptons,'' JHEP \textbf{11} (2018) 032 (\href{https://arxiv.org/abs/1805.08567}{1805.08567}).
\bibitem{Boiarska:2021} I.~Boiarska, A.~Boyarsky, O.~Mikulenko, and M.~Ovchynnikov, ``Constraints from the CHARM experiment on heavy neutral leptons with tau mixing,'' Phys.\ Rev.\ D \textbf{104}, 095019 (2021) (\href{https://arxiv.org/abs/2107.14685}{2107.14685}).
\bibitem{BaBar:2023HNL} BaBar Collaboration, ``Search for heavy neutral leptons using tau lepton decays at BaBar,'' Phys.\ Rev.\ D \textbf{107}, 052009 (2023) (\href{https://arxiv.org/abs/2207.09575}{2207.09575}).
\bibitem{Belle:2024HNL} Belle Collaboration, ``Search for a heavy neutral lepton that mixes predominantly with the tau neutrino,'' Phys.\ Rev.\ D \textbf{109}, L111102 (2024) (\href{https://arxiv.org/abs/2402.02580}{2402.02580}).
\bibitem{Boyarsky:2021BBN} A.~Boyarsky, M.~Ovchynnikov, O.~Ruchayskiy, and V.~Syvolap, ``Improved big bang nucleosynthesis constraints on heavy neutral leptons,'' Phys.\ Rev.\ D \textbf{104}, 023517 (2021) (\href{https://arxiv.org/abs/2008.00749}{2008.00749}).
\bibitem{HNLdarkBBN:2026} P.~S.~B.~Dev, Q.-F.~Wu, and X.-J.~Xu, ``Cosmological bounds on heavy neutral leptons with dark decay channels,'' Phys.\ Rev.\ D \textbf{113}, 063532 (2026) (\href{https://arxiv.org/abs/2507.12270}{2507.12270}).
\bibitem{Froustey:2020} J.~Froustey, C.~Pitrou, and M.~C.~Volpe, ``Neutrino decoupling including flavour oscillations and primordial nucleosynthesis,'' JCAP \textbf{12} (2020) 015 (\href{https://arxiv.org/abs/2008.01074}{2008.01074}).
\bibitem{Abdughani:2024} M.~Abdughani and Y.~Reyimuaji, ``Constraining light dark matter and mediator with $B^+\to K^+\nu\bar\nu$ data,'' Phys.\ Rev.\ D \textbf{110}, 055013 (2024) (\href{https://arxiv.org/abs/2309.03706}{2309.03706}).
\bibitem{Berezhnoy:2024} A.~Berezhnoy and D.~Melikhov, ``$B\to K^* M_X$ vs $B\to K M_X$ as a probe of a scalar-mediator dark matter scenario,'' Europhys. Lett. \textbf{145}, 14001 (2024) (\href{https://arxiv.org/abs/2309.17191}{2309.17191}).
\bibitem{Hong:2026} X.~Hong, X.-G.~He, and M.-W.~Li, ``A light DM model for large $B\to K+\mathrm{invisible}$ and $K\to\pi+\mathrm{invisible}$ decays and its implications for $B_s$--$\bar B_s$ mixing and neutron EDM,'' (\href{https://arxiv.org/abs/2602.08523}{2602.08523}) (2026).
\bibitem{CMS:HEPData} CMS Collaboration, HEPData record for the neutral bottom-associated Higgs search, \href{https://www.hepdata.net/record/ins2878311}{HEPData record}.
\bibitem{CMS:B2G24008} CMS Collaboration, ``Search for charged Higgs bosons decaying into top and bottom quarks in lepton+jets final states in proton-proton collisions at $\sqrt{s}=13$~TeV,'' JHEP \textbf{10} (2026) 013 (\href{https://arxiv.org/abs/2512.24471}{2512.24471}), CMS-B2G-24-008, \href{https://cms-results.web.cern.ch/cms-results/public-results/publications/B2G-24-008/}{CMS public results}.
\end{thebibliography}
\end{document}